\pdfoutput=1
\documentclass[conference]{IEEEtran}
\IEEEoverridecommandlockouts
\usepackage{cite}
\usepackage{amsmath,amssymb,amsfonts}
\usepackage{graphicx}
\usepackage[table]{xcolor}
\usepackage[hidelinks,hypertexnames=false]{hyperref}
\usepackage{etoolbox}
\AtBeginEnvironment{table}{\centering}\AtBeginEnvironment{table*}{\centering}
\AtBeginEnvironment{figure}{\centering}\AtBeginEnvironment{figure*}{\centering}

\usepackage{booktabs}
\usepackage{array}
\usepackage{multirow}
\usepackage{algorithm}
\usepackage[noend]{algpseudocode}
\usepackage{pgfplots}
\usepackage{pgfplotstable}
\usepgfplotslibrary{groupplots}
\usetikzlibrary{arrows.meta, positioning, calc, shapes.geometric, decorations.pathreplacing}
\definecolor{oiblue}{HTML}{337499}   \definecolor{oiorange}{HTML}{D18C3D} \definecolor{oigreen}{HTML}{38947B}
\definecolor{oiverm}{HTML}{BA7036}   \definecolor{oipurple}{HTML}{AA889B} \definecolor{oisky}{HTML}{8AB1C6}
\definecolor{oiyellow}{HTML}{B8AC61} \definecolor{oigray}{HTML}{6E6E6E}
\colorlet{leaf}{oiblue} \colorlet{sepone}{oiorange} \colorlet{septop}{oiverm}
\colorlet{oursc}{oiblue} \colorlet{ourslc}{oisky} \colorlet{romec}{oiorange} \colorlet{fapc}{oiverm}
\colorlet{deltac}{oigreen} \colorlet{dijc}{oigray} \colorlet{annot}{black!72}
\pgfplotsset{
  compat=1.18,
  every axis/.append style={font=\footnotesize, line width=0.5pt, tick style={black!55, line width=0.4pt},
    axis line style={black!55}, major grid style={black!9, line width=0.3pt}, grid=major,
    label style={font=\footnotesize}, tick label style={font=\scriptsize}, title style={font=\footnotesize}},
  every axis legend/.append style={font=\scriptsize, draw=none, fill=white, fill opacity=0.85, text opacity=1,
    cells={anchor=west}, inner sep=1pt, row sep=-1pt},
  log ticks with fixed point,
  okabe/.style={cycle list={
    {oiblue, mark=*}, {oiorange, mark=square*}, {oigreen, mark=triangle*}, {oiverm, mark=diamond*},
    {oipurple, mark=pentagon*}, {oisky, mark=*, densely dashed}, {oiyellow, mark=square*, densely dashed},
    {oigray, mark=triangle*, densely dashed}, {black, mark=diamond*, densely dashed}, {oiblue!60!black, mark=otimes*, densely dashed}},
    every axis plot/.append style={line width=0.8pt, mark size=1.4pt}},
  paper axis/.style={axis x line*=bottom, axis y line*=left, grid=none, ymajorgrids, major grid style={black!9, line width=0.3pt},
    tick label style={font=\scriptsize}, label style={font=\footnotesize}, unbounded coords=discard},
  top legend/.style={legend style={font=\scriptsize, draw=none, fill=none, at={(0.5,1.02)}, anchor=south,
    /tikz/every even column/.append style={column sep=7pt}}, legend cell align=left},
  bar legend/.style={legend image code/.code={\draw[##1, draw=none] (0cm,-0.075cm) rectangle (0.26cm,0.075cm);}},
  graph names/.style={x tick label style={rotate=40, anchor=north east, font=\scriptsize, inner sep=1pt}, xtick style={draw=none}},
  time ticks/.style={log basis y=10, yticklabel={\pgfmathtruncatemacro\e{round(\tick)}%
    \ifcase\numexpr\e+4\relax 100\,\textmu s\or 1\,ms\or 10\,ms\or 0.1\,s\or 1\,s\or 10\,s\or 100\,s\or 1000\,s\or $10^4$\,s\else ?\fi}},
  times ticks/.style={log basis y=10, yticklabel={\pgfmathtruncatemacro\e{round(\tick)}%
    \ifcase\numexpr\e+2\relax $0.01\times$\or $0.1\times$\or $1\times$\or $10\times$\or $100\times$\or $1000\times$\or $10^4\times$\else ?\fi}},
  ours/.style={oursc, line width=0.9pt, solid, mark=*, mark size=1.25pt},
  ours light/.style={ourslc, line width=0.9pt, solid, mark=triangle*, mark size=1.5pt},
  ours dotted/.style={oursc, line width=0.8pt, densely dotted, mark=o, mark size=1.2pt, mark options={solid, fill=white}},
  rome/.style={romec, line width=0.9pt, densely dashed, mark=square*, mark size=1.15pt, mark options={solid}},
  fastapsp/.style={fapc, line width=0.9pt, densely dashed, mark=square*, mark size=1.15pt, mark options={solid}},
  deltastep/.style={deltac, line width=0.9pt, densely dashed, mark=diamond*, mark size=1.5pt, mark options={solid}},
  dijkstra/.style={dijc, line width=0.9pt, densely dotted, mark=triangle*, mark size=1.4pt, mark options={solid}},
  vendor/.style={black, line width=0.8pt, mark options={solid, fill=white}, mark size=1.3pt},
  ours bar/.style={fill=oursc, draw=none}, ours bar light/.style={fill=oursc!42, draw=none},
  rome bar/.style={fill=romec, draw=none},
  delta bar/.style={fill=deltac, draw=none}, delta bar light/.style={fill=deltac!40, draw=none},
}
\tikzset{peakline/.style={black!45, densely dotted, line width=0.6pt},
  refline/.style={black!55, line width=0.5pt},                                    %
  sepline/.style={black!40, densely dashed, line width=0.45pt},                   %
  value label/.style={font=\tiny, text=annot, inner sep=1pt},                     %
  key label/.style={font=\scriptsize, text=black, inner sep=1.5pt},                %
  ratio arrow/.style={black!60, line width=0.45pt, {Stealth[length=2.2pt, width=2pt]}-{Stealth[length=2.2pt, width=2pt]}}}
\usetikzlibrary{patterns}%
\pgfplotsset{
  love axis/.style={axis background/.style={fill=black!5, draw=none}, axis line style={draw=none},     %
    grid=major, major grid style={white, line width=0.6pt, solid},                                    %
    tick align=outside, tick pos=left, major tick length=2pt, minor tick length=1.2pt,               %
    tick style={black!50, line width=0.4pt}, tick label style={font=\scriptsize}, label style={font=\footnotesize}},
  love bar axis/.style={love axis, xmajorgrids=false, xtick style={draw=none}},   %
  love hbar axis/.style={love axis, ymajorgrids=false, ytick style={draw=none}},  %
  inside legend/.style={legend pos=#1, legend cell align=left, legend style={draw=black!25, line width=0.3pt,
    fill=white, fill opacity=1, text opacity=1, font=\scriptsize, inner sep=1.5pt, row sep=0pt}},  %
  inside legend/.default=north west,
  box legend/.style={legend image code/.code={\draw[##1] (0cm,-0.08cm) rectangle (0.28cm,0.1cm);}},  %
}
\tikzset{bar edge/.style={draw=black!70, line width=0.3pt},                              %
  hatched/.style={postaction={pattern=north east lines, pattern color=#1}}, hatched/.default=white, %
  bar value/.style={font=\scriptsize, text=black!80, inner sep=1pt},                       %
  rot label/.style={bar value, rotate=90, anchor=west}}                                    %

\newcommand{\DgemmRate}{22.5}

\newcommand{\MinPlusPct}{72}
\newcommand{\MinPlusRate}{16.1}

\def\ApspGraphs{25}
\def\ApspOneDeltaWins{23}

\def\ApspOneDeltaMedian{5.1}
\def\ApspOneDeltaMax{132}
\def\ApspSixteenDeltaWins{18}

\def\ApspSixteenDeltaMedian{1.2}

\def\ApspOneDijWins{23}

\def\ApspOneDijMedian{9.6}

\def\ApspSixteenDijWins{22}

\def\ApspSixteenDijMedian{3.1}

\def\ClosureScalingRange{4.1--8.6}

\def\ScaleOneRegion{2.9--9.3}
\def\ScaleSecondRegion{2.0--2.2}
\def\LeadSixtyFourFinan{1.6}
\def\LeadSixtyFourNet{4.9}
\def\LeadSixtyFourEmailEnron{0.4}
\def\LeadSixtyFourWing{0.9}
\def\GapScaleSixtyFour{22--58}

\def\StreamOne{22.8}
\def\StreamSixteen{27.6}
\def\BottleneckGraphs{25}
\def\BottleneckWins{23}

\def\BottleneckMedian{16}
\def\BottleneckMax{63}
\def\BottleneckBoostMax{59}
\def\BottleneckVsTropical{12}
\def\QueryNets{11}
\def\QueryOneDeltaRange{2.0--4.6}
\def\QuerySixteenDeltaRange{3.5--7.2}
\def\QueryBlockDeltaRange{19--37}
\def\PhastSingleRange{2.1--2.6}

\def\PhastBlockRange{1.7--4.1}
\def\PrepCHRange{9.7--17}
\def\PrepCCHRange{19--43}
\def\ReuseLast{10}
\def\PhastRefOne{67.1}
\def\PhastRefSixteen{29.2}
\def\MinPlusRate{16.0}

\def\DgemmRate{22.3}
\def\MinPlusPct{72}

\def\KernelYmax{30}

\def\GpuRomeGeo{3.1}
\def\GpuRomeWins{16}
\def\GpuRomeOf{16}
\def\GpuRomeRange{1.7--5.5}

\def\GpuRomeAllGeo{2.8}
\def\GpuRomeAllWins{26}
\def\GpuRomeAllOf{26}

\def\GpuRomeGeoRtx{1.7}

\def\GpuRomeLargeGeo{6.3}
\def\GpuRomeLargeRange{3.6--12}

\def\GpuRomeLargeNMin{110{,}971}
\def\GpuRomeLargeNMax{180{,}895}
\def\GpuRomeLargeOwnGeo{4.3}

\def\GpuRomeGeoLfour{2.3}

\def\GpuVsCugraphGeo{31}

\def\GpuVsGunrockGeo{612}

\def\GpuVsAddsGeo{375}

\def\GpuVsFwGeo{18}

\def\GpuVsFwOf{26}
\def\GpuVsFwWins{22}

\def\GpuVsEclGeo{89}

\def\GpuVsFastApspOneGeo{122}

\def\GpuAddsKilled{7}

\def\GpuFactorShareMedian{49}
\def\GpuFactorShareMin{16}
\def\GpuFactorShareMax{77}

\def\GpuSymShareMedian{31}

\def\GpuClosureShareMedian{35}

\def\GpuPhaseGraphs{36}
\def\GpuFactorShareBigMedian{40}
\def\GpuClosureShareBigMedian{47}

\def\GpuPhaseSyncRatioMedian{1.2}

\def\GpuCpuFactorSlowMedian{1.3}
\def\GpuCpuFactorSlowMax{99}
\def\GpuCpuFactorSlowMaxGraph{EB\_8192\_256}
\def\GpuCpuFactorSlowOf{30}

\def\GpuVsCpuSixteenGeo{49}

\def\GpuVsCpuSixteenRange{8.5--341}

\def\GpuKernNNum{16384}
\def\GpuKernN{16{,}384}
\def\GpuMinPlusRate{20.8}

\def\GpuSgemmRate{33.2}
\def\GpuMinPlusPct{63}

\def\GpuSolveRate{8.1}
\def\GpuStrsmRate{28.6}
\def\GpuSolvePct{28}
\def\GpuInverseRate{2.7}
\def\GpuStrtriRate{5.2}
\def\GpuInversePct{51}

\def\GpuKernelYmax{40}
\def\GpuKernelXmin{256}
\def\GpuKernelXmax{16384}

\def\GpuSrPlusProdGeo{0.98}

\def\GpuSrTimesRange{0.99--1.01}
\def\GpuSrBottleneckRange{1.05--1.06}
\def\GpuSrDblRange{1.8--3.7}
\def\GpuSrMaxRelErr{2\cdot10^{-5}}

\def\GpuSrCheckCols{64}

\def\GpuMultiMax{8}

\def\GpuFapEightGeo{95}
\def\GpuFapEightRange{42--170}

\def\GpuFapOneGeo{455}
\def\GpuFapOneRange{147--778}
\def\GpuFapOneVsEightGeo{62}

\def\GpuFapEightRoadsRange{215--630}

\def\GpuEffEight{14--29}

\def\GpuEffEightClosure{49--77}

\def\GpuEffEightReuse{24--41}

\def\GpuFapEffEight{83--129}
\def\GpuFloorShareEight{71--90}
\def\GpuRoadEightUSATNY{0.28}
\def\GpuRoadEightUSATBAY{0.39}
\def\GpuRoadEightUSATCOL{0.39}
\def\GpuFapCloSpeedEightGeo{5.0}
\def\GpuMaxNMulti{524{,}288}

\def\GpuMaxNMultiTB{1.1}
\def\GpuMaxNMultiTime{1.21}
\def\GpuMaxNMultiTimeGpus{7}
\def\GpuMemGB{180}
\def\GpuPerNode{8}
\def\GpuHostCPU{Intel Xeon Platinum 8570}

\def\GpuJulia{1.12.6}
\def\GpuCudaJl{6.1.0}

\def\GpuMaxNBound{218{,}000}
\def\GpuMaxNMeasured{204{,}316}

\def\GpuMaxNMeasuredTime{0.59}

\ifnum\GpuRomeWins<\GpuRomeOf\relax\errmessage{The abstract and introduction say faster than ROME on every graph, but GpuRomeWins < GpuRomeOf}\fi
\def\RangeMax#1{\expandafter\RangeMaxAux#1\relax}\def\RangeMaxAux#1--#2\relax{#2}%
\newif\ifshowtodos \showtodosfalse

\newcommand{\nnz}{\operatorname{nnz}}

\newcommand{\sr}{\ensuremath{+}}
\newcommand{\sm}{\ensuremath{\times}}

\newcommand{\extadd}{\mathbin{\tikz[baseline=0pt, line width=0.4pt, >={Straight Barb[length=1.6pt, width=2.8pt]}]{\draw[<->] (-0.46em,0.25em) -- (0.46em,0.25em); \draw[<->] (0,-0.21em) -- (0,0.71em);}}}

\newcommand{\algpart}[4]{%
  \hrule height #1 \vspace{2pt}
  \refstepcounter{algorithm}\label{#2}\noindent\textbf{Algorithm~\thealgorithm}\ \ #3
  \vspace{2pt}\hrule height 0.4pt \vspace{1pt}
  {\footnotesize #4}\vspace{1pt}}
\newenvironment{alggroup}{\noindent\begin{minipage}[t]{\columnwidth}}{\hrule height 0.8pt\end{minipage}}
\newcommand{\x}{\ensuremath{\times}}

\begin{document}
\bstctlcite{IEEEexample:BSTcontrol}

\title{Direct Solution of Algebraic Path Problems}
\author{\IEEEauthorblockN{Richard Samuelson}
\IEEEauthorblockA{University of Florida\\Gainesville, FL, USA}
\and
\IEEEauthorblockN{Itay Kadosh}
\IEEEauthorblockA{University of Florida\\Gainesville, FL, USA}
\and
\IEEEauthorblockN{James Fairbanks}
\IEEEauthorblockA{University of Florida\\Gainesville, FL, USA}}
\maketitle

\begin{abstract}
The Floyd--Warshall algorithm, which solves the all-pairs shortest path (APSP) problem, is closely related to Gaussian elimination. The algorithm's time complexity is cubic in the number of vertices of the input graph. However, if the input graph is sparse, then direct methods for sparse linear systems can be adapted to accelerate it. We introduce an approach based on sparse LU factorization. It factorizes the graph, inverts one of the factors, then uses backward substitution to obtain the result. This division of labor is advantageous because the backward substitution step, which does most of the work, is easy to parallelize. Furthermore, the factorization is independently useful: it can be used to compute single-source and single-target shortest path queries faster than Dijkstra's algorithm. Both the algorithm and its implementation are generic over Conway semirings, and can also be used to solve maximum-capacity problems. On an NVIDIA B200 GPU, our hybrid implementation computes all-pairs distances faster than the state-of-the-art GPU implementation of sparse Floyd--Warshall on every graph of its test set (\GpuRomeGeo\x{} geometric mean), and on \GpuMultiMax{} GPUs it is 60\x{} faster than Fast-APSP.
\end{abstract}

\begin{IEEEkeywords}
all-pairs shortest paths, algebraic path problem, semiring, sparse direct solver, GPU, parallel algorithms
\end{IEEEkeywords}

\section{Introduction}
\label{sec:intro}

The all-pairs shortest path (APSP) problem asks for the distances between all pairs of vertices in a weighted graph. The classical algorithm for this problem, Floyd--Warshall, is closely related to Gaussian elimination. This connection has been used to accelerate Floyd--Warshall on sparse graphs. The SuperFW algorithm~\cite{sao2020superfw} applies techniques from sparse direct methods to solve the APSP problem on multicore CPUs. ROME~\cite{luo2026rome} applies the same techniques on GPUs, with coarsening strategies to avoid irregular work. Fast-APSP~\cite{yang2023fastapsp} partitions the graph, running Floyd--Warshall on the parts and Dijkstra's algorithm between them. All three methods compute the APSP matrix directly, in one pass.

We compute the star $A^*$ in two passes, first factorizing $A$ and then solving against the identity. The factorization is a sparse LU factorization, so that $A^* = U^*L^*$~\cite{backhouse1975}, and the solve inverts the upper triangular factor and then solves a triangular system with $n$ right-hand sides, as LAPACK computes the inverse of a matrix~\cite{anderson1999lapack}. The factorization is irregular, but the solve, which does most of the work, is not: its rows are independent, so they can be computed in parallel without write conflicts, and on several GPUs without communication. The two-pass approach thus confines the irregularity to the factorization. On graphs with small separators, the total work is also less than that of SuperFW (Section~\ref{sec:parallel}).

The factorization is independently useful. As in numerical linear algebra, it can be computed once and reused: a single-source or single-target query is a pair of sparse triangular solves, which is faster than Dijkstra's algorithm and $\Delta$-stepping~\cite{meyer2003delta}. Furthermore, since Gaussian elimination requires only addition, multiplication, and a star operation, the algorithm is generic over Conway semirings. For example, the same code computes maximum-capacity paths.

On an NVIDIA B200 GPU, our implementation computes all-pairs distances faster than ROME on every graph of ROME's test set (\GpuRomeGeo\x{} geometric mean). On \GpuMultiMax{} GPUs, it is 60\x{} faster than Fast-APSP on Fast-APSP's test graphs (\GpuFapEightGeo\x{} end to end). On one CPU core, it is faster than $n$ runs of $\Delta$-stepping on \ApspOneDeltaWins{} of the \ApspGraphs{} graphs of the SuperFW and ROME test sets (median \ApspOneDeltaMedian\x), and on 16 cores it remains faster on \ApspSixteenDeltaWins{} of them. On the DIMACS road networks, single-source queries are \QueryOneDeltaRange\x{} faster than $\Delta$-stepping on one core.

Our contributions are:
\begin{enumerate}
\item a factor--invert--solve algorithm for the star of a sparse matrix over a Conway semiring, with a hybrid CPU--GPU and a multi-GPU implementation;
\item an analysis of its work and parallelism, including why the solve, which carries most of the work, is free of write conflicts; and
\item an evaluation against ROME, Fast-APSP, $\Delta$-stepping, Dijkstra's algorithm, and PHAST.
\end{enumerate}
The algebra and its complexity bounds are known~\cite{carre1971,backhouse1975,pan1989path,planken2012}; our contributions are the algorithm's design for parallel hardware, its implementation, and its evaluation.

\section{Background}
\label{sec:background}

\paragraph{Semirings} A \emph{semiring} $(\mathbb{S}, +, \times, 0, 1)$ is a set $\mathbb{S}$ with two binary operations, $+$ and $\times$, with the following properties for all $\alpha, \beta, \gamma \in \mathbb{S}$:
\begin{itemize}\setlength{\itemsep}{0pt}\setlength{\parskip}{0pt}
\item \textbf{\boldmath $+$ associativity}: $(\alpha + \beta) + \gamma = \alpha + (\beta + \gamma)$
\item \textbf{\boldmath $+$ commutativity}: $\alpha + \beta = \beta + \alpha$
\item \textbf{\boldmath $0$ neutral element of $+$}: $\alpha + 0 = \alpha$
\item \textbf{\boldmath $\times$ associativity}: $(\alpha\beta)\gamma = \alpha(\beta\gamma)$
\item \textbf{\boldmath $1$ neutral element of $\times$}: $\alpha 1 = 1 \alpha = \alpha$
\item \textbf{\boldmath distributivity of $\times$ over $+$}:\newline $(\alpha + \beta)\gamma = \alpha\gamma + \beta\gamma$, \ $\gamma(\alpha + \beta) = \gamma\alpha + \gamma\beta$
\item \textbf{\boldmath $0$ absorbing for $\times$}: $\alpha 0 = 0 \alpha = 0$
\end{itemize}
\noindent Unlike in a ring, elements need not have additive inverses. Matrices and vectors over a semiring can be added and multiplied in the usual way, using the semiring's operations in place of ordinary arithmetic. For all $p \times q$ matrices $A$ and $B$ and $q \times r$ matrices $C$, the sum $A + B$ and the product $AC$ are given by the formulas
\begin{equation}
(A + B)_{ij} = A_{ij} + B_{ij}, \qquad (AC)_{ik} = \sum_{j=1}^{q} A_{ij} C_{jk}.
\label{eq:matops}
\end{equation}
Every semiring is preordered by the relation $\alpha \leq \beta$ if and only if $\alpha + \gamma = \beta$ for some $\gamma \in \mathbb{S}$. This is called the semiring's \emph{canonical preorder}; it extends to matrices elementwise. We refer the reader to Gondran and Minoux~\cite{gondran2008} for a comprehensive treatment.

\paragraph{Residuation} A semiring is \emph{idempotent} if its addition is idempotent: $\alpha + \alpha = \alpha$. It is \emph{finitely complete} if it has a top element $\top \in \mathbb{S}$, and if every pair of elements $\alpha, \beta \in \mathbb{S}$ has a greatest lower bound $\alpha \wedge \beta \in \mathbb{S}$. It is a \emph{residuated lattice} if it is idempotent, finitely complete, and has two binary operations $\backslash$ and $/$, called \emph{residuals}, with the following properties for all $\alpha, \beta, \gamma \in \mathbb{S}$:
\begin{itemize}\setlength{\itemsep}{0pt}\setlength{\parskip}{0pt}
\item \textbf{\boldmath $\backslash$ adjunction}: $\alpha\beta \leq \gamma \iff \beta \leq \alpha\backslash\gamma$
\item \textbf{\boldmath $/$ adjunction}: $\beta\alpha \leq \gamma \iff \beta \leq \gamma/\alpha$
\end{itemize}
\noindent If the multiplication $\times$ is commutative, then the two residuals collapse to a single operation: $\alpha\backslash\beta = \beta/\alpha$. Matrices and vectors over a residuated lattice themselves admit meets and residuals. For all $p \times q$ matrices $A$ and $B$ and $p \times r$ matrices $C$, the meet $A \wedge B$ and the residual $A\backslash C$ are given by the formulas
\begin{equation}
(A \wedge B)_{ij} = A_{ij} \wedge B_{ij}, \qquad (A\backslash C)_{jk} = \bigwedge_{i=1}^{p} A_{ij}\backslash C_{ik}.
\label{eq:matres}
\end{equation}

\paragraph{Stars} A \emph{Conway semiring} is a semiring equipped with a star operation $(\,\cdot\,)^*$ satisfying the sum-star and product-star identities
\begin{equation*}
(\alpha + \beta)^* = (\alpha^*\beta)^*\alpha^*, \qquad (\alpha\beta)^* = 1 + \alpha(\beta\alpha)^*\beta.
\end{equation*}
The $n \times n$ matrices over a Conway semiring themselves form a Conway semiring~\cite{bloom1993iteration} whose star is defined recursively by the formula
\begin{equation}
\begin{bmatrix} \alpha & b^{\mathsf T} \\ c & D \end{bmatrix}^* = \begin{bmatrix} \alpha^* + \alpha^*b^{\mathsf T}S^*c\alpha^* & \alpha^*b^{\mathsf T}S^* \\ S^*c\alpha^* & S^* \end{bmatrix},
\label{eq:blockstar}
\end{equation}
where $S = D + c\alpha^*b^{\mathsf T}$ is the Schur complement of $\alpha$. The recursion terminates at $n = 1$, for which ${\begin{bmatrix} \alpha \end{bmatrix}^* = \begin{bmatrix} \alpha^* \end{bmatrix}}$.

\begin{figure}[t]
\centering
\input{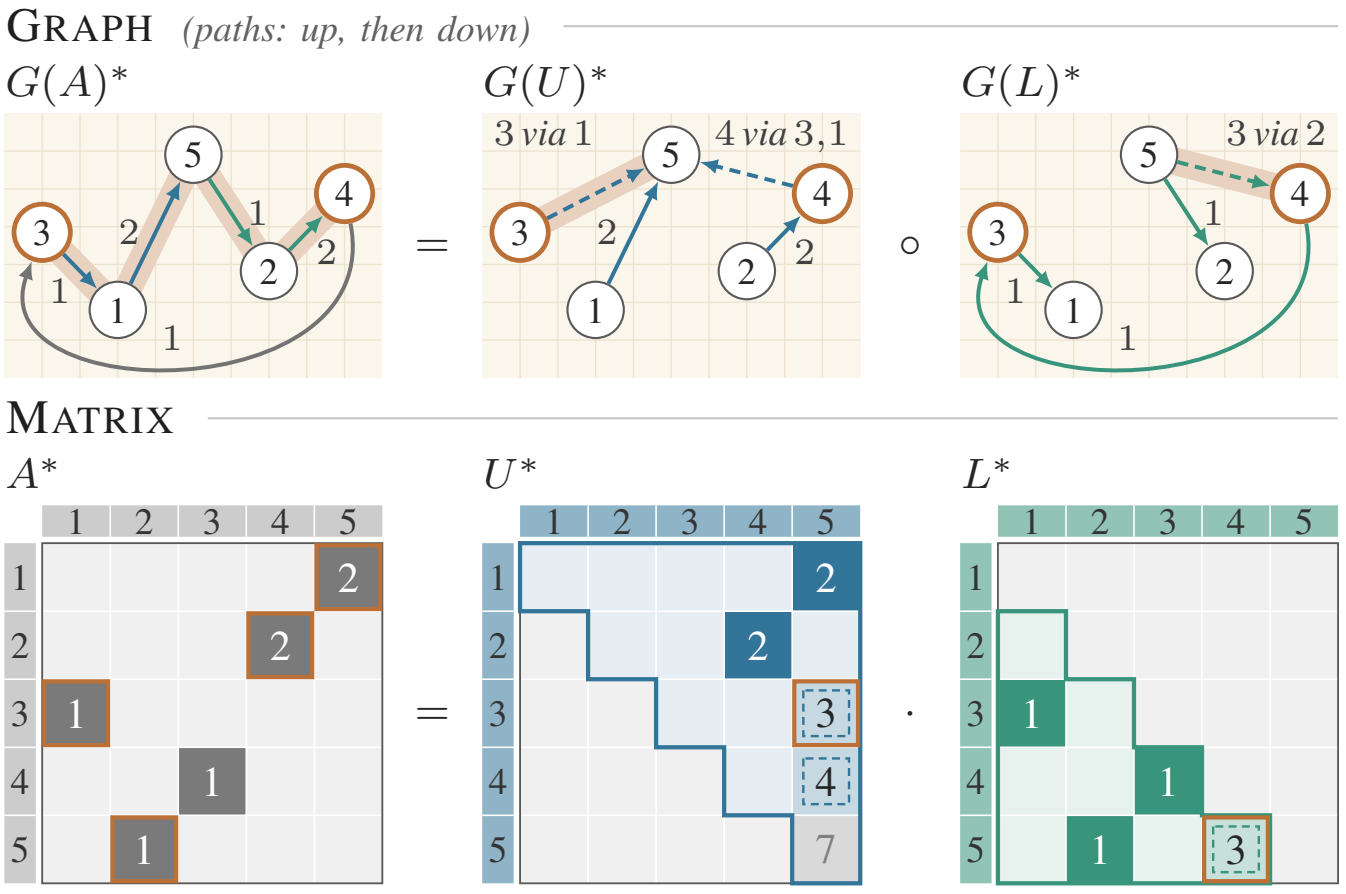}
\caption{From a graph to two triangular matrices. Paths in the 5-cycle $G(A)$ wind around its cycle, so its all-pairs paths, the star $A^*$ of its matrix $A$, are hard to compute directly. Eliminating vertices $1,\dots,5$ factorizes $A$ into an upper triangular $U$ and a lower triangular $L$, whose graphs $G(U)$ (arcs up) and $G(L)$ (arcs down) are acyclic apart from diagonal loops (here $u_{55}=7$, gray), so their stars are easy; fill is dashed, with its route~\cite{rose1978}. ${}^*$: all paths, or the star; $\circ$: concatenation. $A^*=U^*L^*$~\cite{backhouse1975}: $a^*_{34}=u_{35}+l_{54}=3+3=6$.}
\label{fig:factor}
\end{figure}

\paragraph{Graphs} Following Kepner and Gilbert~\cite{kepner2011graph}, arc-weighted directed graphs are identified with their adjacency matrices (Figure~\ref{fig:factor}): for a graph $G = (V, E)$ with weights $w_{ij} \in \mathbb{S}$ in a semiring, the entry $A_{ij}$ is $w_{ij}$ if $(i, j) \in E$ and $0$ otherwise. Conversely, the \emph{sparsity pattern} of a matrix $A$ is the unweighted graph $G(A) = (V, E)$ whose arcs are the positions of its nonzero entries. We write $n = |V|$ and $m = |E|$.

\paragraph{Examples} The \emph{probability} semiring, extended with $+\infty$~\cite{mohri2002semiring}, and the \emph{tropical} and \emph{bottleneck} semirings are listed in Table~\ref{tab:semirings}. The probability star is $\alpha^* = 1/(1 - \alpha)$ for $\alpha < 1$ and $+\infty$ otherwise. The tropical star is $\alpha^* = 0$ for $\alpha \geq 0$ and $-\infty$ otherwise. The bottleneck star is constant: $\alpha^* \equiv +\infty$. The tropical and bottleneck semirings are also commutative, residuated lattices; see Table~\ref{tab:residuated}. All three semirings are $\omega$-continuous (hence Conway~\cite{droste2009semirings}), so the star of a matrix $A$ is an infinite sum
\begin{equation}
A^* = \sum_{k = 0}^{\infty} A^k.
\label{eq:closedform}
\end{equation}
Over the probability semiring, $A^* = (I - A)^{-1}$ whenever $A$ is finite and has spectral radius less than $1$~\cite{berman1994}. Over the tropical semiring, $A^*$ is the all-pairs shortest path matrix; over the bottleneck semiring, the all-pairs bottleneck path matrix. The problem of computing $A^*$ is called the \emph{algebraic path problem}.

\begin{table}[t]
\caption{Semirings.}
\label{tab:semirings}
\footnotesize
\setlength{\tabcolsep}{6pt}
\centering
\begin{tabular}{@{}llcccc@{}}
\toprule
Semiring & $\mathbb{S}$ & $\sr$ & $\sm$ & $0$ & $1$ \\
\midrule
probability & $[0, +\infty]$ & $+$ & $\times$ & $0$ & $1$ \\
tropical & $[-\infty, +\infty]$ & $\min$ & $+$ & $+\infty$ & $0$ \\
bottleneck & $[-\infty, +\infty]$ & $\max$ & $\min$ & $-\infty$ & $+\infty$ \\
\bottomrule
\end{tabular}

\vspace{8pt}
\caption{Residuated lattices.}
\label{tab:residuated}
\footnotesize
\begin{tabular}{@{}llccc@{}}
\toprule
Semiring & $\mathbb{S}$ & $\wedge$ & $\backslash$ & $\top$ \\
\midrule
tropical & $[-\infty, +\infty]$ & $\max$ & $-$ & $-\infty$ \\
bottleneck & $[-\infty, +\infty]$ & $\min$ & $\rightarrow^\dagger$ & $+\infty$ \\
\bottomrule
\end{tabular}\\[3pt]
{$^\dagger$The implication of G\"odel logic: $\alpha \rightarrow \beta = +\infty$ if $\alpha \le \beta$, and $\beta$ otherwise.}
\end{table}

\paragraph{Fixed-point problems} For all vectors $b$, the product $x = A^*b$ solves the linear fixed-point problem $Ax + b = x$. Over the probability semiring, this is equivalent to the linear problem $(I - A)x = b$. Over the tropical semiring, it generalizes the single-target shortest path problem: given a supersink and arcs of weight $b_i$ from every vertex $i$, the entry $x_i$ is the length of a shortest path from $i$ to the supersink. In particular, if $b = e_j$ is an elementary vector, then $x$ solves the classical single-target shortest path problem with sink $j$. Symmetrically, the single-source shortest path problem is solved by $x^\mathsf{T} = b^\mathsf{T}A^*$. Over the bottleneck semiring, these solve the single-target and single-source bottleneck path problems, respectively.

\paragraph{Gaussian elimination} The Floyd--Warshall algorithm, which computes $A^*$, is closely related to Gaussian elimination. It can be adapted~\cite{carre1971,backhouse1975} (\textproc{DenseGetrf}, Algorithm~\ref{alg:factor}) to compute triangular matrices $L$ and $U$ such that $A^* = U^* L^*$. Since the star of a triangular matrix is itself triangular, this is a UL factorization of $A^*$. Products $L^*b$, $U^*b$ and residuals $L^*\backslash b$, $U^*\backslash b$ can be computed by forward and backward substitution (\textproc{DenseTrsm}, Algorithm~\ref{alg:solve}) without realizing the stars $L^*$ and $U^*$. Products $A^*b$ and residuals $A^*\backslash b$ can be computed by applying $L^*$ and $U^*$ sequentially: $A^*b = U^*(L^*b)$ and $A^*\backslash b = L^*\backslash(U^*\backslash b)$.

\section{Algorithm}
\label{sec:algorithm}

\begin{figure}[t]
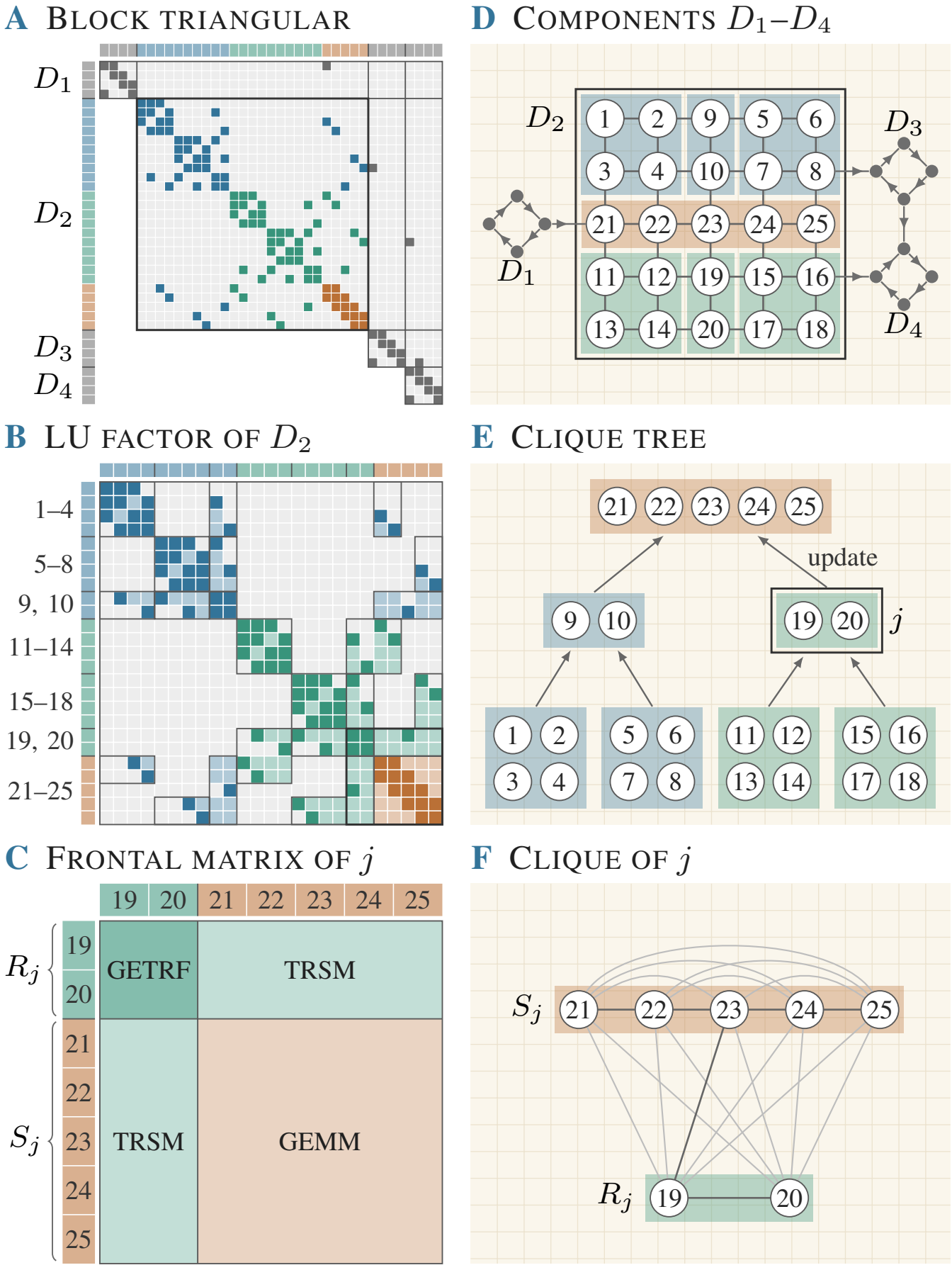

\centering
\providecommand{\Dcomp}{D}%
\begingroup
\definecolor{paperbgc}{HTML}{FAF6EC}\definecolor{paperlnc}{HTML}{ECE3CF}%
\colorlet{cA}{oiblue}\colorlet{cB}{oigreen}\colorlet{cR}{oiverm}\colorlet{cN}{oigray}%
\begin{tikzpicture}[x=1pt, y=1pt, line join=miter,
    paperbg/.style={fill=paperbgc}, paperln/.style={draw=paperlnc, line width=0.25pt},
    cellbg/.style={fill=black!7},                                        %
    cellsep/.style={draw=white, line width=0.3pt}, hair/.style={line width=0.22pt},
    entry/.style={fill=#1},                                              %
    fillin/.style={fill=#1!38},                                          %
    strip/.style={fill=#1!55},                                           %
    tick/.style={draw=black!65, line width=0.35pt},                      %
    part/.style={fill=#1, fill opacity=0.34},                            %
    frame/.style={draw=black!65, line width=0.35pt},
    blockline/.style={draw=black!65, line width=0.35pt},
    snblock/.style={draw=black!65, line width=0.35pt},                   %
    zoom/.style={draw=black!80, line width=0.55pt},                      %
    kern11/.style={fill=cB!62}, kern12/.style={fill=cB!30}, kern22/.style={fill=cR!30},
    klab/.style={font=\scriptsize, text=black!88, inner sep=0pt},        %
    hnum/.style={font=\scriptsize, text=black!80, inner sep=0pt},
    brace/.style={draw=black!60, line width=0.35pt, decorate, decoration={brace, mirror, amplitude=2pt}},
    vtx/.style={circle, draw=black!65, line width=0.35pt, fill=white, minimum size=10pt, inner sep=0pt,
      font=\scriptsize, text=black!85},
    svtx/.style={circle, fill=cN, minimum size=3.4pt, inner sep=0pt},    %
    cedge/.style={draw=cN, line width=0.45pt},                           %
    midarrow/.style={draw=cN, line width=0.45pt, -{Latex[length=3.2pt, width=2.6pt]}},   %
    gedge/.style={draw=black!60, line width=0.5pt},                      %
    fedge/.style={draw=black!26, line width=0.4pt},                      %
    tarc/.style={draw=black!60, line width=0.45pt, -{Latex[length=3pt, width=2.4pt]}},
    lab/.style={font=\footnotesize, inner sep=0pt},
    clab/.style={font=\footnotesize, inner sep=0pt},
    ann/.style={font=\scriptsize, text=black!80, inner sep=0pt}]
  \input{figures/sysstyle.tex}%
  \input{figures/fig1-love/layout.tex}
  \ifdefined\FoneNaturalBB\else\useasboundingbox (figtl) rectangle (figbr);\fi%
  \input{figures/fig1-love/paper.tex}
  \input{figures/fig1-love/btf.tex}
  \input{figures/fig1-love/graph.tex}
  \input{figures/fig1-love/lu.tex}
  \input{figures/fig1-love/tree.tex}
  \input{figures/fig1-love/front.tex}
  \input{figures/fig1-love/clique.tex}
  \foreach \l/\t in {A/{Block triangular}, D/{Components $\Dcomp_1$--$\Dcomp_4$}, B/{LU factor of $\Dcomp_2$},
      E/{Clique tree}, C/{Frontal matrix of $j$}, F/{Clique of $j$}}{%
    \node[sys numeral, anchor=base west] (headletter) at (head\l) {\l};
    \node[sys title, anchor=base west] at ([xshift=4pt]headletter.base east) {\t};}
\end{tikzpicture}%
\endgroup
\caption{Three levels of granularity. (A,~D)~A graph with components $D_1$--$D_4$ and its block triangular matrix. (B,~E)~$D_2$, a $5\times5$ grid in nested-dissection order: its LU factor (light: fill) and clique tree. (C,~F)~Node~$j$: its frontal matrix and clique, with residual~$R_j$ and separator~$S_j$.}
\label{fig:schematic}
\end{figure}

\begin{figure}[t]
\begin{alggroup}
\algpart{0.8pt}{alg:factor}{Factorization}{%
\begin{algorithmic}[1]
\Procedure{BlockGetrf}{$A$}\Comment{$A$ block triangular}
  \For{$k = 1, \dots, c$}
    \State $A_{kk}^* = U_k^*L_k^*$ by \Call{ChordalGetrf}{$A_{kk}$}
  \EndFor
\EndProcedure
\Procedure{ChordalGetrf}{$A$}\Comment{$A$ strongly connected}
  \For{$j = 1, \dots, s$}\Comment{postorder}
    \State $F \gets \left[\begin{smallmatrix} A_{RR} & A_{RS} \\ A_{SR} & 0 \end{smallmatrix}\right]$\Comment{$R = R_j$, $S = S_j$}
    \ForAll{children $i$ of $j$}
      \State $F \gets F \extadd M_i$\Comment{extend-add}
    \EndFor
    \State $F_{11}^* = U_{11}^*L_{11}^*$ by \Call{DenseGetrf}{$F_{11}$} \label{alg:getrf}
    \State $L_{21} \gets F_{21}U_{11}^*$; \ $U_{12} \gets L_{11}^*F_{12}$\Comment{\textproc{DenseTrsm}}
    \State $M_j \gets F_{22} + L_{21}U_{12}$\Comment{GEMM} \label{alg:gemm}
  \EndFor
\EndProcedure
\Procedure{DenseGetrf}{$A$}
  \For{$p = 1, \dots, n$}
    \State $\sigma \gets A_{pp}^*$\Comment{star of the pivot}
    \State $A_{ip} \gets A_{ip}\,\sigma$ \ for $i > p$ \label{alg:scale}
    \State $A_{ik} \gets A_{ik} + A_{ip}A_{pk}$ \ for $i, k > p$
  \EndFor
\EndProcedure
\end{algorithmic}}
\end{alggroup}
\end{figure}

\begin{figure}[t]
\begin{alggroup}
\algpart{0.8pt}{alg:solve}{Solve}{%
\begin{algorithmic}[1]
\Procedure{BlockGetrs}{$A, B$}\Comment{$X = A^*B$}
  \For{$k = c, \dots, 1$}
    \State $X_k \gets A_{kk}^*\bigl(B_k + \sum_{l>k} A_{kl}X_l\bigr)$\Comment{\textproc{ChordalTrsm}, twice}
  \EndFor
\EndProcedure
\Procedure{ChordalTrsm}{$U, Y$}\Comment{$Y \gets U^*Y$}
  \For{$j = s, \dots, 1$}\Comment{top-down; subtrees in parallel}
    \State $Y_{R} \gets Y_{R} + U_{12}Y_{S}$\Comment{GEMM}
    \State $Y_{R} \gets U_{11}^*Y_{R}$ by \Call{DenseTrsm}{$U_{11}, Y_R$}
  \EndFor
\EndProcedure
\Procedure{DenseTrsm}{$U, Y$}\Comment{$Y \gets U^*Y$}
  \For{$p = n, \dots, 1$}
    \State $Y_p \gets U_{pp}^*\,Y_p$\Comment{star of the pivot} \label{alg:solvestar}
    \State $Y_i \gets Y_i + U_{ip}Y_p$ \ for $i < p$
  \EndFor
\EndProcedure
\end{algorithmic}}
\end{alggroup}
\end{figure}

\textproc{DenseGetrf} takes $O(n^3)$ time, and a solve with its factors, two triangular solves (\textproc{DenseTrsm} and its mirror image), takes $O(n^2k)$ time, where $k$ is the number of right-hand sides. For sparse matrices $A$, we borrow techniques from sparse direct methods to accelerate them. We permute $A$ to block upper triangular form and factorize only its diagonal blocks $A_{kk}$; each factorization takes as input an \emph{elimination ordering} of the block's symmetrized sparsity pattern. This ordering induces a chordal completion $G^+_k = (V_k, E^+_k)$ of $G(A_{kk} + A_{kk}^\mathsf{T})$; let $\omega_k$ be its clique number and $\mu_k$ the sum $\mu_k = |V_k| + |E^+_k|$. We write $\omega = \max_k \omega_k$ and $\mu = \sum_k \mu_k$. Factorizing the diagonal blocks (\textproc{BlockGetrf}, Algorithm~\ref{alg:factor}) then takes $O(n\omega^2)$ time, and a solve (\textproc{BlockGetrs}, Algorithm~\ref{alg:solve}) takes $O((m + \mu)k)$ time. We compute $A^*$ by factorizing the diagonal blocks with \textproc{BlockGetrf} and then solving $X = A^*I$ with \textproc{BlockGetrs}, for a composite running time of $O(n(m + \mu))$, since $\omega^2 \leq \mu$. Since $\mu \leq 2n\omega$, these are also $O((m + n\omega)k)$ and $O(mn + n^2\omega)$. The sparse algorithms have the same worst-case complexity as their dense counterparts, since $A$ may not admit elimination orderings with small clique numbers. Furthermore, the problem of finding an optimal elimination ordering is NP-hard~\cite{yannakakis1981}. We therefore compute orderings with heuristics such as approximate minimum degree (AMD)~\cite{amestoy1996amd}, approximate minimum fill (AMF)~\cite{rothberg1998}, and nested dissection (ND)~\cite{george1973,karypis1998metis}, which run in polynomial time and are effective in practice.

\paragraph{Symbolic factorization} The symbolic factorization sees only the sparsity pattern $G(A)$. Tarjan's algorithm~\cite{tarjan1972} is used to find, in time $O(n + m)$, a symmetric permutation that puts $A$ into block upper triangular form~\cite{duff1978btf} (Figure~\ref{fig:schematic}A, D); from here on, $A$ denotes the permuted matrix, and reading results in the original labels is a permutation (Section~\ref{sec:apsp}). The patterns of the diagonal blocks $A_{11}, \ldots, A_{cc}$ are the strongly connected components of $G(A)$, and the off-diagonal blocks $A_{kl}$, $k < l$, hold the arcs between them. Each diagonal block is symmetrized, and an elimination ordering of $G(A_{kk} + A_{kk}^\mathsf{T})$ is computed. Since $A_{kk}$ is strongly connected, this pattern is connected, and its ordering is transformed into a single clique tree, a supernodal elimination tree~\cite{liu1990etree}; the clique trees of all diagonal blocks take $O(n\omega)$ time. Each node $j$ of a tree is a clique, split into its \emph{residual} $R_j$ and \emph{separator} $S_j$ vertices. We write $n_j = |R_j|$ and $a_j = |S_j|$, and number the nodes of each tree $j = 1, \ldots, s$ in postorder. %

\paragraph{Numeric factorization} Only the diagonal blocks need to be factorized, as in unsymmetric sparse solvers~\cite{davis2010klu}: \textproc{BlockGetrf} factorizes each diagonal block as $A_{kk}^* = U_k^*L_k^*$. When $A$ is strongly connected, it has a single diagonal block, and this is the factorization $A^* = U^*L^*$ of Section~\ref{sec:background}. Each block is factorized by \textproc{ChordalGetrf}, an adaptation of the multifrontal Cholesky algorithm~\cite{liu1992multifrontal}: the nodes $j = 1, \ldots, s$ of its tree are visited in order, and each node $j$ assembles a dense \emph{frontal matrix} of order $n_j + a_j$ from the entries of $A_{kk}$ in the rows and columns of $R_j$, as well as updates received from the children of $j$, combined by the extend-add operator $\extadd$. The front is then factorized by three dense kernels: \textproc{DenseGetrf} factorizes its residual block, \textproc{DenseTrsm} forms the two panels, and GEMM forms the update matrix sent to the parent of $j$.

\paragraph{Solves} In block form, the fixed-point problem $Ax + b = x$ reads $x_k = A_{kk}x_k + \bigl(b_k + \sum_{l>k} A_{kl}x_l\bigr)$ for each diagonal block $k$, so $x = A^*b$ is computed by block back substitution (\textproc{BlockGetrs}): $x_k = A_{kk}^*\bigl(b_k + \sum_{l>k} A_{kl}x_l\bigr)$ for $k = c, \ldots, 1$. The off-diagonal blocks are applied as sparse matrix--vector products, and each star $A_{kk}^* = U_k^*L_k^*$ by two chordal triangular solves (\textproc{ChordalTrsm} and its mirror image). \textproc{ChordalTrsm} visits the nodes $j = s, \ldots, 1$ in reverse order: at each node, GEMM adds the contribution $U_{12}b_S$ of the separator to $b_R$, and \textproc{DenseTrsm} applies the star of the residual block, $b_R \gets U_{11}^* b_R$. Products from the right, $b^\mathsf{T}A^*$, are computed by block forward substitution, and the residuals $A^*\backslash b$ and $b^\mathsf{T}/A^*$ analogously. A single-target query solves against an elementary vector $e_t$: the solve with $L^*$ is zero outside the path from the node containing $t$ to the root, so it visits only that path, and components that cannot reach $t$ are skipped. This path is the reach of $e_t$ in the clique tree~\cite{gilbert1988peierls,gilbert1994predicting} and the search space of an elimination-tree query on a customizable contraction hierarchy~\cite{dibbelt2016cch,bauer2016searchspace}. This fast path does not change the bounds.

\paragraph{Star} The star $X = A^*$ is computed by solving $X = A^*I$ with \textproc{BlockGetrs}. The diagonal blocks of $X$ are the stars $A_{kk}^* = U_k^*L_k^*$, each a pair of triangular solves with the identity as right-hand side: $X_{kk} \gets U_k^*I$, followed by $X_{kk} \gets X_{kk}L_k^*$. The first exploits the sparsity of its right-hand side: its result $U_k^*$ is upper triangular, and a special-purpose triangular star algorithm skips the zero part. This improves the constant factor but not the complexity, since the second solve is against a dense right-hand side regardless. An off-diagonal block $X_{kl} = A_{kk}^*\sum_{i>k} A_{ki}X_{il}$ is nonzero only if the $k$-th component reaches the $l$-th in $G(A)$: for each $l$, we find the components that reach it and compute block column $l$ from them alone. When $A$ is symmetric, there are no off-diagonal blocks, and this step is skipped.

\section{Parallelism and Analysis}
\label{sec:parallel}

Algorithms~\ref{alg:factor} and~\ref{alg:solve} work at three levels of granularity: blocked, chordal, and dense (Figure~\ref{fig:schematic}). The algorithms adapt classical methods from sparse direct solvers, and they inherit their parallelism~\cite{liu1992multifrontal,amestoy2001mumps}. The analysis uses the work--depth model~\cite{blelloch1996programming}, in which the work is the number of operations and the depth the length of the longest chain of dependent operations.

\begin{table}[t]
\caption{Work and depth of all-pairs shortest paths (CREW PRAM).}
\label{tab:workdepth}
\small
\centering
\setlength{\tabcolsep}{4pt}
\begin{tabular}{@{}lll@{}}
\toprule
Method & Work & Depth \\
\midrule
Floyd--Warshall & $O(n^3)$ & $O(n)$ \\
Dijkstra, $n$ sources & $O(n(m + n\log n))$ & $O(m + n\log n)$ \\
SuperFW & $O(n^2\rho)^\dagger$ & $O(\rho\log^2 n)^\dagger$ \\
Ours & $O(n(m + \mu))$ & $O(h + d\log n)$ \\
\bottomrule
\end{tabular}

\smallskip
{\footnotesize $h$: weighted clique-tree height (each node weighted by the size of its residual); $d$: nodes on that path; in the solves, both summed along the longest chain of components. $^\dagger$Under ideal nested dissection~\cite{sao2020superfw}; $\rho = |R_s|$, the size of the root clique.\par}
\end{table}

\paragraph{Numeric factorization} The diagonal blocks of $A$ can be factored independently. Within each block, dependencies are determined by the clique tree computed during the symbolic factorization step: parents can be processed only after their children. Within each node, the dense kernels are constrained by a chain of $n_j$ pivots, which need to be processed sequentially. Hence, the depth of the factorization is $O(h + d\log n)$, where $h$ is the weighted height of the clique tree (each node weighted by the size of its residual), $d$ the number of nodes on that path, and $\log n$ the depth of the reductions in each node's update and assembly.

\paragraph{Solves} Solves process diagonal and off-diagonal blocks. Unlike in the factorization, the diagonal blocks are not independent: each must be processed after its out-neighbors in the condensation of $G(A)$. Within each block, the solve mirrors the factorization: nodes are processed after their children (in the solve with $L_k^*$) or their parents (with $U_k^*$), and fronts are limited by a chain of $n_j$ substitutions. Each chordal solve therefore has depth $O(h + d\log n)$, and the blocked solve the sum of these depths along the heaviest path of the condensation. When the right-hand side has many columns, an additional form of parallelism is available: the columns are independent, adding work but no depth. A solve with $k$ columns does $O(k(m + \mu))$ work at the depth of a single solve. In the star, with $n$ columns, this is the main source of parallelism.

\paragraph{Comparison with SuperFW} The algorithm SuperFW~\cite{sao2020superfw} also borrows techniques from sparse direct solvers. However, instead of factorizing the input matrix and solving against the factor, it performs Gaussian elimination directly. At each node $j$ in the clique tree, the algorithm updates the distances among the vertices of $j$ and of its descendants $\operatorname{dsc}(j)$ and ancestors $\operatorname{anc}(j)$, for a total work of $O\big(\sum_j n_j \big(n_j + \sum_{i \in \operatorname{dsc}(j)} n_i + \sum_{i \in \operatorname{anc}(j)} n_i\big)^2\big)$. Under some additional assumptions on the clique tree, this shrinks to $O(n^2\rho)$, where $\rho$ is the size of the root clique (Table~\ref{tab:workdepth}). Under the same assumptions, each column of $L$ has $O(\rho\log n)$ nonzeros, so our star costs $O(n^2\rho\log n)$, at most a logarithmic factor more than SuperFW. On a two-dimensional mesh ordered by nested dissection, the root clique has $\Theta(\sqrt n)$ vertices and $\mu = O(n\log n)$~\cite{george1973}, so SuperFW does $\Theta(n^2\sqrt n)$ work and our star $O(n^2\log n)$.

\section{Implementation on CPUs}
\label{sec:impl}

The solver is written in Julia~\cite{bezanson2017} and supports multiple semirings, including all the semirings in Table~\ref{tab:semirings}. Julia's multiple dispatch system makes the solver extensible: additional semirings can be added by implementing methods for addition, multiplication, the star, and a few other operations. It contains numerical kernels for performing linear algebra computations on dense semiring matrices. The matrix multiplication (GEMM) kernel follows Goto and van de Geijn~\cite{goto2008}; the others, for triangular solves (TRSM), LU factorization (GETRF), and triangular inversion (TRTRI), are recursive or blocked and spend most of their time in GEMM. The kernels are parallelized by recursive fork--join on Julia tasks.

\paragraph{Parallelism} The factorization is only parallel within nodes. If the nodes near the top of the clique tree are large, as is often the case, this suffices, since they dominate the work; otherwise, as on road networks, the factorization is essentially serial. Solves parallelize over right-hand sides unless too few are available, in which case the solver exploits subtree parallelism instead. A block of right-hand sides can be stored by columns, or by rows with each vertex's values contiguous; in the row layout, a front's kernels are matrix--matrix products. In the star, the solve $X \gets XL^*$ uses the row layout, and blocks of queries use whichever layout is faster.

\section{Implementation on GPUs}
\label{sec:gpu}

\begin{figure}[t]
\centering
\input{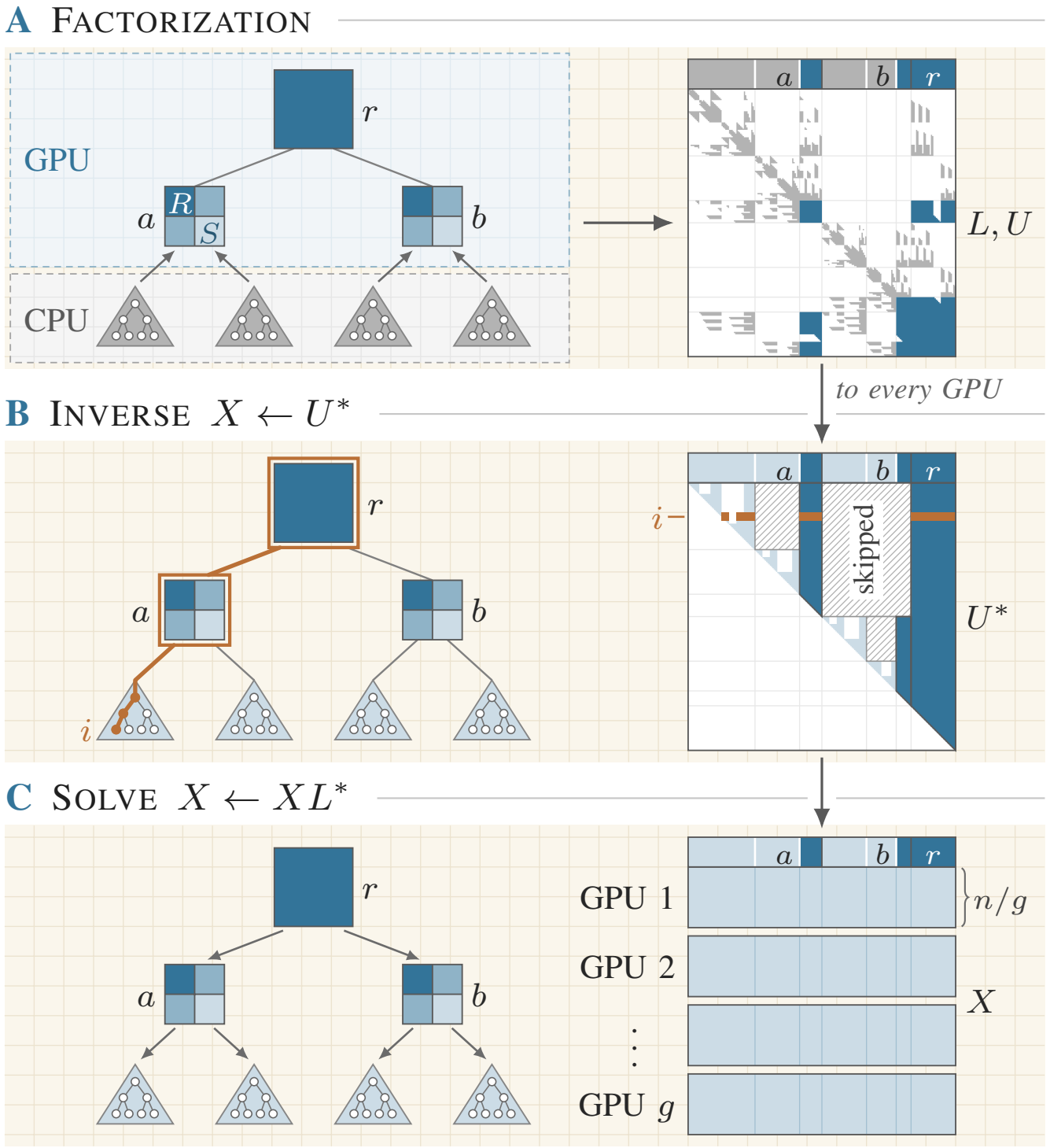}
\caption{How the star runs on CPUs and GPUs. (A)~Factorization: CPU threads factorize the many small subtrees of the clique tree; when they are done, the GPU factorizes the few large fronts at its top. (B)~Inverse $X \gets U^*$: row~$i$ of $U^*$ is nonzero only on the path from~$i$ to the root (orange), so each front updates only the rows of its own subtree, and the rest (hatched) is skipped. (C)~Solve $X \gets XL^*$: each of $g$ GPUs computes its own $n/g$ rows of~$X$, from the root down, without communicating. Squares: fronts (residual~$R$, separator~$S$) of the root~$r$ and its children~$a$,~$b$; triangles: subtrees.}
\label{fig:gpu}
\end{figure}

The symbolic analysis runs on the CPU, the numeric factorization on the CPU and the GPU, and the inverse and the solve on the GPU, in \texttt{Float32} (Figure~\ref{fig:gpu}). Only $A$, the factors and the solve's structure cross the PCIe bus; the $n \times n$ result stays in GPU memory.

\paragraph{Hybrid factorization} The large fronts and all their ancestors form the \emph{top} of the clique tree (Figure~\ref{fig:gpu}A); a smaller front costs less to factorize on the CPU than to launch on the GPU. CPU threads factorize the subtrees below the top while the host prepares the GPU's work; then the GPU factorizes the top level by level, one batched launch per step of the fronts' blocked LU. Through a reusable plan, new weights on the same graph replay these launches as a recorded CUDA graph.

\paragraph{Semiring GEMM} Nearly all GPU arithmetic is a semiring product $C \gets C + AB$, implemented after CUTLASS's SIMT GEMM~\cite{cutlass}: tiles of $C$ per thread block, panels of $A$ and $B$ in shared memory. The kernel gathers columns of $A$ and $C$ through an index vector, so a front updates its separator columns in place. On compute capability 10.0 (the B200), it pairs two additions (\texttt{FADD2}) with a three-input minimum or maximum (\texttt{FMNMX3}), one instruction per multiply-add when the semiring's addition is $\min$ or $\max$.

\paragraph{Inverse} Row $i$ of $U^*$ is nonzero only on the fronts on the path from the front of $i$ to the root, the reach of $e_i$~\cite{gilbert1988peierls}. In the star, the top is the large fronts and their ancestors. A top front updates only the rows of its subtree, which are contiguous in postorder (Figure~\ref{fig:gpu}B); this leaves 0.3--3\% of the work of an unrestricted $X \gets U^*$ on road networks and 10--31\% on meshes. Below the top, a single launch follows every row's path up to the top, one warp per row; the small fronts inside the top are batched, one launch per level.

\paragraph{Solve} The solve $X \gets XL^*$ traverses the tree from the root down. A front reads its separator columns, finished by its ancestors, and writes only its residual columns, so no two threads write the same entry and no atomic operations are needed. Below the top, the fronts are many and small; they are launched in layers of subtrees, from the top down, with one thread per row and subtree. On meshes and road networks, 86--99\% of the fronts have a single residual vertex; for the solve, chains of such fronts are merged into relaxed supernodes~\cite{ashcraft1989relaxed}, padded with the semiring zero.

\paragraph{Several GPUs and memory} Each of $g$ GPUs computes a contiguous block of $n/g$ rows of the output (Figure~\ref{fig:gpu}C); the graph is not partitioned. Every GPU holds a full copy of the factors and of the solve's structure (megabytes, against gigabytes of output), which the first GPU builds and copies to the others. After this copy, no data moves between GPUs. The output stays distributed, in the original labels. Equal blocks balance the load: the slowest GPU's star takes 2.2\% longer than the mean (median over graphs and GPU counts; at most 13.3\%). The output takes $4n^2$ bytes, plus a workspace of $n$ times the largest separator, so one B200 (\GpuMemGB\,GB) holds stars up to $n \approx \GpuMaxNBound$, and $g$ GPUs up to $n \approx \GpuMaxNBound \times \sqrt{g}$.

\paragraph{Precision} On the graphs with real weights, the \texttt{Float32} distances differ from those of Dijkstra's algorithm in \texttt{Float64} by at most $3.8 \times 10^{-7}$ relative, on 64 sampled rows per graph. Integer distances are exact below $2^{24}$.

\section{Evaluation}
\label{sec:eval}

\subsection{Setup}
\label{sec:setup}

\paragraph{Hardware} GPU results use NVIDIA B200 GPUs (\GpuMemGB\,GB HBM3e, \GpuPerNode{} per node, NVLink) with \GpuHostCPU{} hosts. CPU results use one node with two 64-core AMD EPYC 7702 processors: eight NUMA regions of 16 cores, 1\,TB of memory, and \StreamSixteen\,GB/s per region (STREAM triad). Threads are pinned; up to 16 threads use their region's memory, and more use interleaved memory, for every code. On an RTX PRO 6000 (Blackwell), the closest current GPU to ROME's RTX 4090~\cite{luo2026rome}, and on an L4 (Ada), our solver is \GpuRomeGeoRtx\x{} and \GpuRomeGeoLfour\x{} faster than ROME on its test set (geometric means, with earlier versions of our library); neither GPU pairs additions with a three-input minimum, and the L4 has no three-input minimum, so the advantage does not rely on these instructions.
\paragraph{Software and timing} We use Julia \GpuJulia{} and CUDA.jl \GpuCudaJl, with \texttt{Float64} on CPUs and \texttt{Float32} on GPUs, the precision of ROME and Fast-APSP. Times are wall-clock, from the graph in memory to the full $n \times n$ distance matrix in memory, including the symbolic analysis; the output is allocated (on CPUs, also first touched) before the timer starts, except by Fast-APSP, and renumbering the result to the original labels is excluded on CPUs. For ROME we time its elimination tree, its allocations without the output, and its computation, and take the fastest of its builds with the default, 400, and 800 leaf sizes; Fast-APSP is timed as its artifact runs it, including METIS and the path matrix it also computes. Julia's first-call compilation (up to 36\,s; it can be cached, which we did not do) is excluded, as are the baselines' builds. The implementation is the open-source Julia package PATHPACK.jl (\textcolor{oiblue}{\url{https://github.com/AlgebraicJulia/PATHPACK.jl}}).
\paragraph{Baselines} ROME~\cite{luo2026rome} and Fast-APSP~\cite{yang2023fastapsp} run from their authors' artifacts on the same GPUs, graphs, and weights. We do not run SuperFW~\cite{sao2020superfw}; ROME reports 14.7--244.5\x{} end-to-end speedups over a public 32-thread implementation of it~\cite{luo2026rome}. On CPUs, the all-pairs baselines are $n$ single-source runs spread over the cores: GAP's $\Delta$-stepping~\cite{beamer2015gap}, with \texttt{double} weights and $\Delta$ tuned per graph, and our Dijkstra's algorithm. $\Delta$-stepping is usually the faster one, but it slows down when the weights span many orders of magnitude (oilpan: $10^{-21}$ to $10^{7}$). For queries we also compare with PHAST and customizable contraction hierarchies~\cite{delling2013phast,dibbelt2016cch} (RoutingKit).
\paragraph{Orderings} On CPUs, all-pairs runs use the better of AMF and METIS by fill, both computed within the timed call. On GPUs, where the ordering's time matters next to the star's, a rule on the degrees, evaluated in $O(n)$ time, picks AMF, with the highest-degree vertices eliminated last on graphs with hubs, or breadth-first nested dissection on lattice-like graphs. Queries use AMF alone.
\paragraph{Graphs} Table~\ref{tab:graphs} lists the test graphs: the SuperFW and ROME test sets and larger graphs for all-pairs runs, Fast-APSP's graphs for several GPUs, and the 9th DIMACS road networks~\cite{demetrescu2009dimacs} for queries. SuiteSparse matrices~\cite{davis2011collection} keep SuperFW's weights, $|a_{ij}|$ (1 for pattern matrices), the DIMACS networks their travel times, and the other graphs get uniform random weights in $[1, 100]$.
\begin{table}[t]
\caption{Test graphs.}
\label{tab:graphs}
\centering\footnotesize\setlength{\tabcolsep}{4pt}
\begin{tabular}{@{}llrrr@{}}
\toprule
Set & Graph & $n$ & $\bar d$ & fill \\
\midrule
SuperFW/ROME & USpowerGrid & 4{,}941 & 2.7 & 2.2 \\
             & delaunay\_n13 & 8{,}192 & 6.0 & 5.7 \\
             & EB\_8192\_256 & 8{,}192 & 255.9 & 27 \\
             & G67 & 10{,}000 & 4.0 & 14 \\
             & c-42 & 10{,}471 & 9.5 & 2.1 \\
             & CurlCurl\_0 & 11{,}083 & 9.2 & 18 \\
             & delaunay\_n14 & 16{,}384 & 6.0 & 6.4 \\
             & EB\_16384\_64 & 16{,}384 & 63.9 & 148 \\
             & rgg2d\_14 & 16{,}384 & 128.2 & 6.8 \\
             & rgg3d\_14 & 16{,}384 & 910.0 & 7.0 \\
             & hypercube\_14 & 16{,}384 & 14.0 & 207 \\
             & fe\_sphere & 16{,}386 & 6.0 & 13 \\
             & nd6k & 18{,}000 & 382.2 & 12 \\
             & OPF\_6000 & 29{,}902 & 9.1 & 1.5 \\
             & lpl1 & 32{,}460 & 9.1 & 6.8 \\
             & email-Enron & 33{,}696 & 10.7 & 16 \\
             & t60k & 60{,}005 & 3.0 & 11 \\
             & wing & 62{,}032 & 3.9 & 42 \\
             & delaunay\_n16 & 65{,}536 & 6.0 & 7.7 \\
             & c-69 & 67{,}458 & 8.2 & 8.8 \\
             & oilpan & 73{,}752 & 47.8 & 4.9 \\
             & finan512 & 74{,}752 & 7.0 & 6.4 \\
             & fe\_tooth & 78{,}136 & 11.6 & 23 \\
             & onera\_dual & 85{,}567 & 3.9 & 37 \\
             & net4-1 & 88{,}343 & 26.6 & 2.0 \\
             & luxembourg\_osm$^\dagger$ & 114{,}599 & 2.1 & 2.4 \\
\midrule
Fast-APSP    & 598a & 110{,}971 & 13.4 & 35 \\
             & web-sk-2005 & 121{,}422 & 5.5 & 2.3 \\
             & usroads-48 & 126{,}146 & 2.6 & 3.7 \\
             & fe\_ocean & 143{,}437 & 5.7 & 45 \\
\midrule
Larger       & delaunay\_n17 & 131{,}072 & 6.0 & 8.7 \\
             & rgg\_n\_2\_17\_s0 & 131{,}072 & 11.1 & 4.7 \\
             & 144 & 144{,}649 & 14.9 & 44 \\
             & Dubcova3 & 146{,}689 & 23.8 & 4.0 \\
             & wave & 156{,}317 & 13.6 & 57 \\
             & c-73 & 169{,}422 & 6.6 & 2.1$^\ddagger$ \\
             & cont-300 & 180{,}895 & 5.0 & 21$^\ddagger$ \\
             & thermomech\_dM & 204{,}316 & 6.0 & 10 \\
\midrule
DIMACS       & USA-t-NY & 264{,}346 & 2.8 & 3.5 \\
             & USA-t-BAY & 321{,}270 & 2.5 & 2.8 \\
             & USA-t-COL & 435{,}666 & 2.4 & 2.7 \\
             & USA-t-FLA & 1{,}070{,}376 & 2.5 & 2.6 \\
             & USA-t-NW & 1{,}207{,}945 & 2.3 & 2.5 \\
             & USA-t-NE & 1{,}524{,}453 & 2.5 & 3.0 \\
             & USA-t-CAL & 1{,}890{,}815 & 2.4 & 2.8 \\
             & USA-t-E & 3{,}598{,}623 & 2.4 & 2.8 \\
             & USA-t-W & 6{,}262{,}104 & 2.4 & 2.7 \\
             & USA-t-CTR & 14{,}081{,}816 & 2.4 & 2.9 \\
             & USA-t-USA & 23{,}947{,}347 & 2.4 & 2.9 \\
\bottomrule
\end{tabular}
\par\smallskip{\footnotesize $\bar d$: average degree; fill: $\nnz(L+U)/\nnz(A)$ with AMF. $^\dagger$Also one of Fast-APSP's graphs. $^\ddagger$With the ordering chosen as in Section~\ref{sec:setup}, not AMF.\par}
\end{table}

\subsection{All-pairs shortest paths}
\label{sec:apsp}

\begin{figure*}[t]
\centering
\input{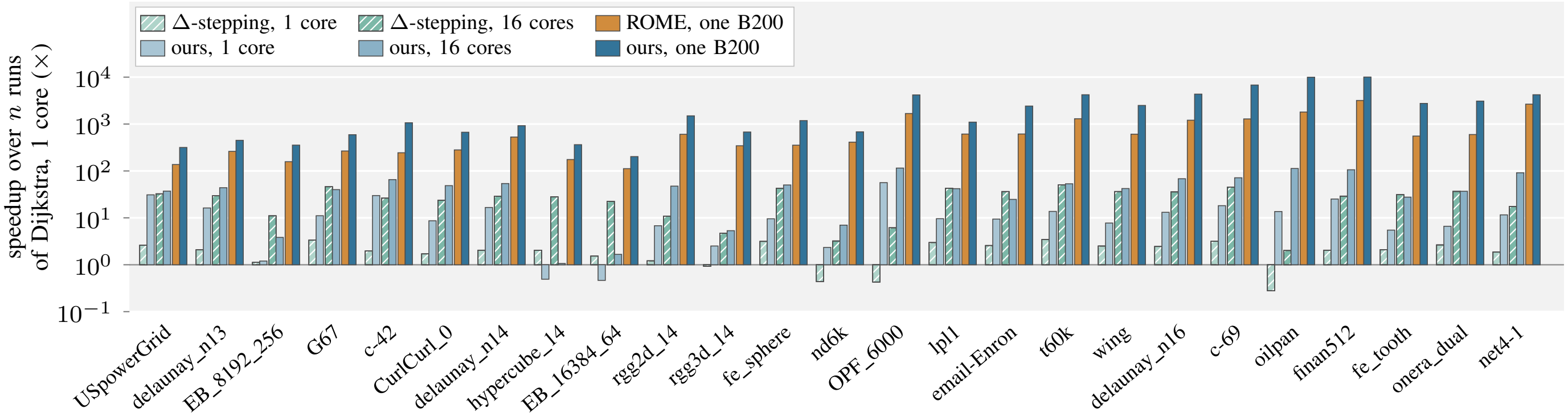}%
\pgfplotstableread{figures/fig-apsp-combined.dat}\apspcombtab%
\tikzset{apspcomb label/.style={bar value, anchor=south, fill=black!5, inner sep=0.6pt},
  apspcomb hatch/.style={postaction={pattern=north east lines, pattern color=white}, postaction={bar edge, fill=none}}}%
\pgfplotsset{apspcomb delta mid/.style={fill=deltac!66, draw=none}, apspcomb ours mid/.style={fill=ourslc, draw=none}}%
\begin{tikzpicture}[trim left=-42pt, trim right=\textwidth-42pt]
\begin{axis}[love bar axis, scale only axis, width=\textwidth-42pt, height=3.6cm,
    ylabel={speedup over $n$ runs\\of Dijkstra, 1 core ($\times$)},
    ylabel style={align=center, inner sep=1pt, at={([xshift=-24pt]axis description cs:0,0.5)}, anchor=south},
    ybar=0pt, bar width=2.4pt, ymode=log, log origin=0, ymin=\ApspCombYmin, ymax=\ApspCombYmax,
    log basis y=10, yticklabel={\pgfmathtruncatemacro\e{round(\tick)}$10^{\e}$},%
    yticklabel style={font=\footnotesize},%
    ytick/.expanded={\ApspCombYticks}, yminorticks=false,
    extra y ticks={1}, extra y tick labels={}, extra y tick style={major grid style={black!40, line width=0.5pt}, major tick length=0pt},
    xtick={0,...,\ApspCombLast}, xticklabels from table={\apspcombtab}{graph}, graph names,
    xmin=-0.6, xmax=\ApspCombLast+0.84,%
    inside legend=north west, legend columns=2, transpose legend, box legend,
    legend style={at={(rel axis cs:0.004,0.985)}, anchor=north west, nodes={inner ysep=1pt},%
      /tikz/every even column/.append style={column sep=5pt}},
  ]
  \addplot[delta bar light, bar edge, apspcomb hatch, bar shift=-6.6pt] table[x=x, y=gap1] {\apspcombtab};
  \addplot[ours bar light, bar edge, bar shift=-4.2pt] table[x=x, y=ours1] {\apspcombtab};
  \addplot[apspcomb delta mid, bar edge, apspcomb hatch, bar shift=-1.2pt] table[x=x, y=gap16] {\apspcombtab};
  \addplot[apspcomb ours mid, bar edge, bar shift=1.2pt] table[x=x, y=ours16] {\apspcombtab};
  \addplot[rome bar, bar edge, bar shift=4.2pt] table[x=x, y=rome] {\apspcombtab};
  \addplot[ours bar, bar edge, bar shift=6.6pt] table[x=x, y=gpu] {\apspcombtab};
  \legend{$\Delta$-stepping{,} 1 core, ours{,} 1 core, $\Delta$-stepping{,} 16 cores, ours{,} 16 cores, ROME{,} one B200, ours{,} one B200}
\end{axis}
\end{tikzpicture}\par%
\caption{All-pairs shortest paths on the SuperFW and ROME test graphs, by $n$: speedup over $n$ runs of Dijkstra's algorithm on one core (ROME: its fastest build per graph). luxembourg\_osm is omitted: its distance matrix exceeds a NUMA region's memory.}
\label{fig:apsp}
\end{figure*}

On one B200, our solver is \GpuRomeRange\x{} faster than ROME on \GpuRomeWins{} of the \GpuRomeOf{} graphs of ROME's test set (geometric mean \GpuRomeGeo\x; Figure~\ref{fig:apsp}) and faster on \GpuRomeAllWins{} of all \GpuRomeAllOf{} SuperFW and ROME graphs (geometric mean \GpuRomeAllGeo\x). On larger graphs ($n$ from \GpuRomeLargeNMin{} to \GpuRomeLargeNMax), excluding delaunay\_n17, rgg\_n\_2\_17\_s0, and thermomech\_dM, on which ROME's distances fail our check, it is \GpuRomeLargeGeo\x{} faster (geometric mean, \GpuRomeLargeRange\x; \GpuRomeLargeOwnGeo\x{} in ROME's own scope, which omits its allocations); the largest graph we ran on one B200, thermomech\_dM ($n = \GpuMaxNMeasured$), takes \GpuMaxNMeasuredTime\,s. These ratios cover different sets of graphs (ROME's test set, all \GpuRomeAllOf{} SuperFW and ROME graphs, the larger graphs, and, in Table~\ref{tab:gpu-baselines}, every graph on which ROME passes our check); all but the one in ROME's own scope use the scope of Section~\ref{sec:setup}. On the graphs each completes with all $n$ sources timed (Table~\ref{tab:gpu-baselines}; geometric means), Fast-APSP on one GPU is \GpuVsFastApspOneGeo\x{} slower, cuGraph \GpuVsCugraphGeo\x, ECL-APSP \GpuVsEclGeo\x, ADDS \GpuVsAddsGeo\x{} (killed at 900\,s on \GpuAddsKilled{} more graphs), and Gunrock \GpuVsGunrockGeo\x; dense Floyd--Warshall on the GPU is \GpuVsFwGeo\x{} slower and faster only on the nearly dense graphs (we win on \GpuVsFwWins{} of \GpuVsFwOf). One B200 computes all distances \GpuVsCpuSixteenGeo\x{} faster than 16 CPU cores (geometric mean, \GpuVsCpuSixteenRange\x). On CPUs (Figure~\ref{fig:apsp}), one core computes all distances faster than $n$ runs of $\Delta$-stepping on \ApspOneDeltaWins{} of the \ApspGraphs{} graphs (median \ApspOneDeltaMedian\x, up to \ApspOneDeltaMax\x) and of Dijkstra's algorithm on \ApspOneDijWins{} (median \ApspOneDijMedian\x); the two losses, EB\_16384\_64 and hypercube\_14, have the highest fill. On 16 cores, the $n$ independent runs scale almost perfectly, while our star scales \ClosureScalingRange\x{} on the large graphs; it stays ahead of Dijkstra's algorithm on \ApspSixteenDijWins{} graphs (median \ApspSixteenDijMedian\x) and of $\Delta$-stepping on \ApspSixteenDeltaWins{} (median \ApspSixteenDeltaMedian\x), losing on the high-fill graphs EB\_8192\_256, EB\_16384\_64, and hypercube\_14 and on G67, email-Enron, and fe\_tooth, and tying on lpl1.

\begin{table}[t]
\caption{Speedup over other GPU codes on one B200.}
\label{tab:gpu-baselines}
\centering\footnotesize\setlength{\tabcolsep}{6pt}
\setlength{\tabcolsep}{3pt}%
\begin{tabular}{@{}lrrrr@{\hspace{3pt}}l@{}}
\toprule
Code & graphs & \multicolumn{4}{c@{}}{our speedup} \\
\cmidrule(l){3-6}
 & & geo.\ mean & median & \multicolumn{2}{c@{}}{max} \\
\midrule
ROME & 35 & 3.5\x & 3.6\x & 12\x & (cont-300) \\
Floyd--Warshall & 26 & 18\x & 21\x & 1{,}103\x & (luxembourg\_osm) \\
cuGraph & 29 & 31\x & 30\x & 665\x & (OPF\_6000) \\
ECL-APSP & 13 & 89\x & 179\x & 2{,}130\x & (luxembourg\_osm) \\
Fast-APSP & 15 & 122\x & 121\x & 495\x & (c-42) \\
ADDS & 8 & 375\x & 488\x & 1{,}189\x & (fe\_sphere) \\
Gunrock & 8 & 612\x & 985\x & 2{,}003\x & (USpowerGrid) \\
\bottomrule
\end{tabular}

\par\smallskip{\footnotesize On the graphs each code completes with all $n$ sources timed; max: the largest speedup, with its graph.\par}
\end{table}

\subsection{Kernels and phases}
\label{sec:phases}

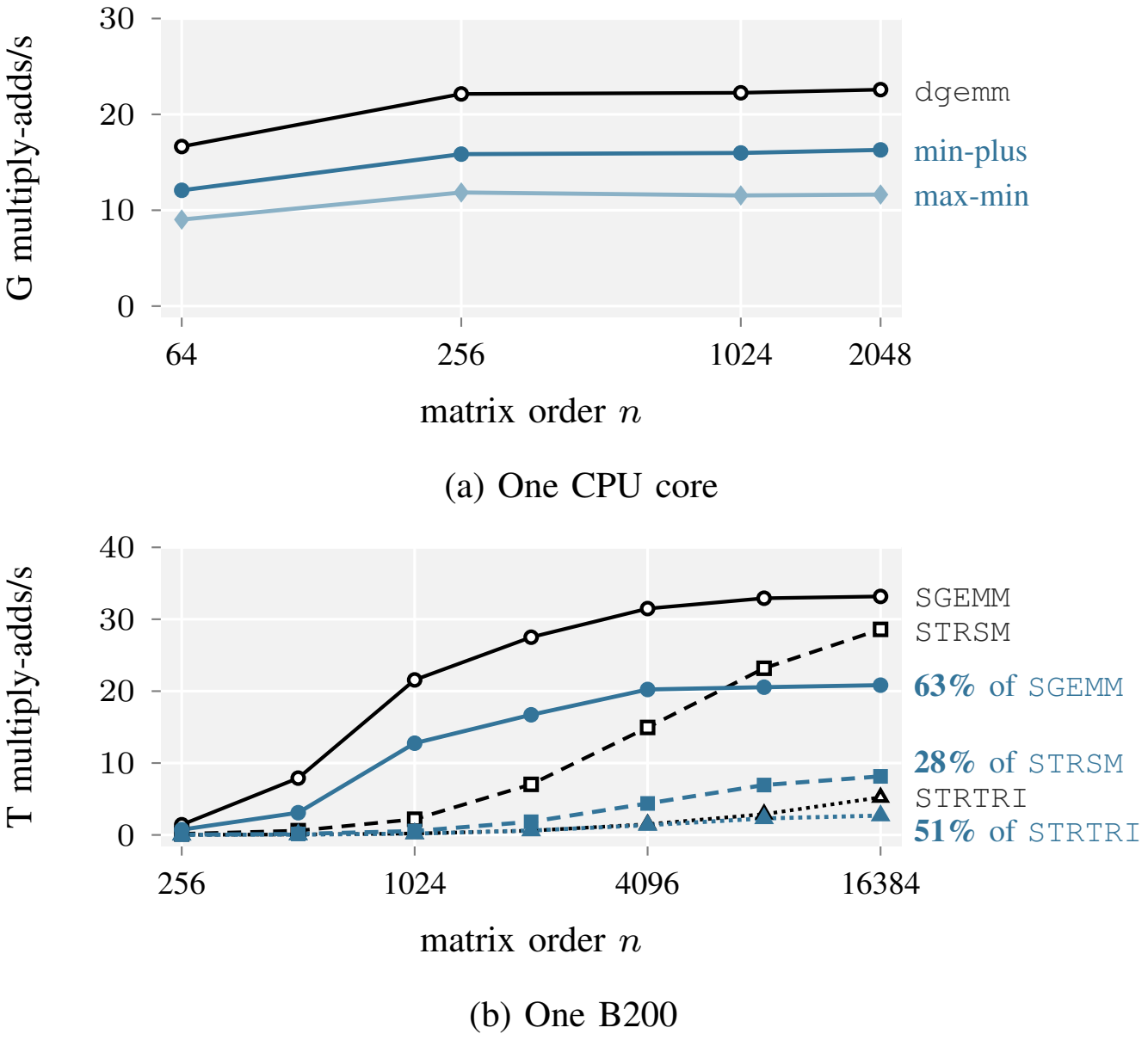
\begin{figure}[t]
\centering
\begin{tikzpicture}[trim left=-34pt, trim right=\columnwidth-34pt]
\begin{axis}[love axis, scale only axis, width=\columnwidth-90pt, height=2.3cm,
    ylabel={G multiply-adds/s}, ylabel style={at={([xshift=-23pt]axis description cs:0,0.5)}, anchor=south},
    xmode=log, log basis x=2, xmin=64, xmax=2048, ymin=0, ymax=\KernelYmax,
    enlarge x limits=0.03, enlarge y limits={value=0.04, lower},%
    xtick={64,256,1024,2048}, xticklabels={64,256,1024,2048}, xminorticks=false, xlabel={matrix order $n$}, clip=false]
  \addplot[vendor, mark=*] table[x=n, y=dgemm] {data/kernels.dat} coordinate[pos=1] (kDgemm);%
  \addplot[ours] table[x=n, y=minplus64] {data/kernels.dat} coordinate[pos=1] (kMinPlus);
  \addplot[ours light, mark=diamond*, mark size=1.5pt] table[x=n, y=maxmin64] {data/kernels.dat} coordinate[pos=1] (kMaxMin);
  \begin{scope}[every node/.style={font=\scriptsize, anchor=base west, inner sep=0pt, xshift=2.5pt, yshift=-2.39pt}]
    \node[text=black!85] at (kDgemm -| {rel axis cs:1,0}) {\texttt{dgemm}};
    \node[text=oursc] at (kMinPlus -| {rel axis cs:1,0}) {min-plus};
    \node[text=oursc] at (kMaxMin -| {rel axis cs:1,0}) {max-min};%
  \end{scope}
\end{axis}
\end{tikzpicture}%
\\[1pt]
{\footnotesize (a) One CPU core}\\[4pt]
\begin{tikzpicture}[trim left=-34pt, trim right=\columnwidth-34pt]
\pgfmathsetmacro\kU{2.3cm/(1.04*\GpuKernelYmax)}%
\pgfmathsetmacro\kYA{\GpuSgemmRate*\kU}\pgfmathsetmacro\kYB{\GpuStrsmRate*\kU}\pgfmathsetmacro\kYC{\GpuMinPlusRate*\kU}%
\pgfmathsetmacro\kYD{\GpuSolveRate*\kU}\pgfmathsetmacro\kYE{\GpuStrtriRate*\kU}\pgfmathsetmacro\kYF{\GpuInverseRate*\kU}%
\def\kPair#1#2{\pgfmathsetmacro\kD{max(0,(7.5-(\csname kY#1\endcsname-\csname kY#2\endcsname))/2)}%
  \expandafter\pgfmathsetmacro\csname kY#1\endcsname{\csname kY#1\endcsname+\kD}%
  \expandafter\pgfmathsetmacro\csname kY#2\endcsname{\csname kY#2\endcsname-\kD}}%
\def\kSweep{\kPair AB\kPair BC\kPair CD\kPair DE\kPair EF\pgfmathsetmacro\kYF{max(\kYF,1)}}%
\kSweep\kSweep\kSweep\kSweep\kSweep\kSweep\kSweep\kSweep\kSweep\kSweep\kSweep\kSweep
\begin{axis}[love axis, scale only axis, width=\columnwidth-90pt, height=2.3cm,
    ylabel={T multiply-adds/s}, ylabel style={at={([xshift=-23pt]axis description cs:0,0.5)}, anchor=south},
    xmode=log, log basis x=2, xmin=\GpuKernelXmin, xmax=\GpuKernelXmax, ymin=0, ymax=\GpuKernelYmax,
    enlarge x limits=0.03, enlarge y limits={value=0.04, lower},%
    xtick={256,1024,4096,16384}, xticklabels={256,1024,4096,16384}, xminorticks=false, xlabel={matrix order $n$},
    clip=false]
  \addplot[vendor, mark=*] table[x=n, y=sgemm] {data/gpu_kernels.dat};
  \addplot[vendor, densely dashed, mark=square*] table[x=n, y=strsm] {data/gpu_kernels.dat};
  \addplot[vendor, densely dotted, mark=triangle*, mark size=1.6pt] table[x=n, y=strtri] {data/gpu_kernels.dat};
  \addplot[ours] table[x=n, y=minplus] {data/gpu_kernels.dat};
  \addplot[ours, densely dashed, mark=square*, mark size=1.15pt, mark options={solid}] table[x=n, y=solve] {data/gpu_kernels.dat};
  \addplot[ours, densely dotted, mark=triangle*, mark size=1.6pt, mark options={solid}] table[x=n, y=inverse] {data/gpu_kernels.dat};
  \begin{scope}[every node/.style={font=\scriptsize, anchor=base west, inner sep=0pt}]
    \def\kName#1#2#3{\node[text=#2, xshift=2.5pt, yshift=#1 pt-2.39pt] at ({axis cs:\GpuKernNNum,0} -| {rel axis cs:1,0}) {#3};}%
    \kName{\kYA}{black!85}{\texttt{SGEMM}}
    \kName{\kYB}{black!85}{\texttt{STRSM}}
    \kName{\kYC}{oursc}{\textbf{\GpuMinPlusPct\%} of \texttt{SGEMM}}
    \kName{\kYD}{oursc}{\textbf{\GpuSolvePct\%} of \texttt{STRSM}}
    \kName{\kYE}{black!85}{\texttt{STRTRI}}
    \kName{\kYF}{oursc}{\textbf{\GpuInversePct\%} of \texttt{STRTRI}}
  \end{scope}
\end{axis}
\end{tikzpicture}%
\\[1pt]
{\footnotesize (b) One B200}
\caption{Min-plus kernels against BLAS, in multiply-adds per second: (a)~the product $C \gets C + AB$ in \texttt{Float64} on one CPU core; (b)~the product, triangular solve, and triangular inverse in \texttt{Float32} on one B200, ours (blue, labeled with their share of NVIDIA's rate) and NVIDIA's (black).}
\label{fig:kernels}
\end{figure}

Nearly all of the arithmetic runs in dense semiring kernels (Section~\ref{sec:impl}). On one CPU core, the min-plus kernel attains \MinPlusRate{} G multiply-adds/s in \texttt{Float64} at $n = 1024$, \MinPlusPct\% of the rate of OpenBLAS's \texttt{dgemm} (\DgemmRate\,G/s; Figure~\ref{fig:kernels}a), although each of its multiply-adds takes two instructions where \texttt{dgemm}'s takes one. On the B200, at $n = \GpuKernN$, the min-plus product attains \GpuMinPlusPct\% of the rate of cuBLAS's \texttt{SGEMM} (\GpuMinPlusRate{} against \GpuSgemmRate\,T multiply-adds/s; Figure~\ref{fig:kernels}b), the triangular solve \GpuSolvePct\% of \texttt{STRSM}'s, and the triangular inverse \GpuInversePct\% of cuSOLVER's \texttt{STRTRI}.

\begin{figure}[t]
\centering
\input{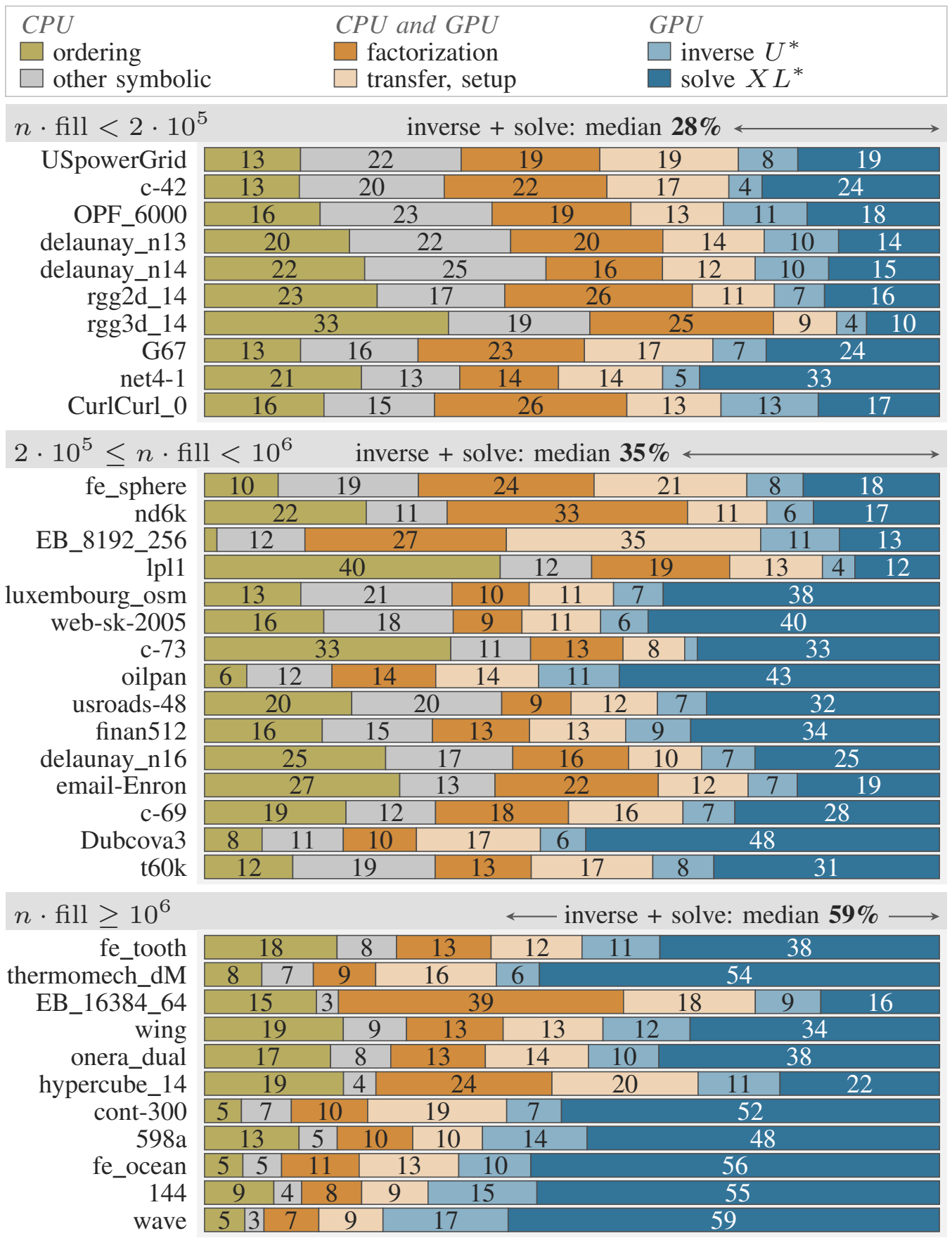}
\caption{Time per step on one B200, by $n\cdot\mathrm{fill}=n\nnz(L{+}U)/\nnz(A)$: ordering and the rest of the symbolic analysis on the CPU; the numeric factorization, and transfer and setup, on the CPU and GPU; the star, inverse $X \gets U^*$ and solve $X \gets XL^*$, on the GPU (arrows: their median share). Each step is synchronized and timed alone (their sum: a median \GpuPhaseSyncRatioMedian\x{} an untimed call). Unlabeled slivers: 2\%.}
\label{fig:phases}
\end{figure}

The symbolic analysis and the factorization take \GpuFactorShareMedian\% of the summed step times (median over \GpuPhaseGraphs{} graphs, \GpuFactorShareMin--\GpuFactorShareMax\%; Figure~\ref{fig:phases}), the symbolic analysis alone \GpuSymShareMedian\%, and the star \GpuClosureShareMedian\%, although the GPU performs nearly all of the arithmetic. The star's work, $O(n(m + \mu))$ (Section~\ref{sec:algorithm}), grows faster with $n$ than the symbolic analysis's: on the graphs with more than 50{,}000 vertices, the star's share rises to \GpuClosureShareBigMedian\% and the factorization's falls to \GpuFactorShareBigMedian\%. Factorizing on the CPU alone makes the whole call \GpuCpuFactorSlowMedian\x{} slower (median over \GpuCpuFactorSlowOf{} graphs), and up to \GpuCpuFactorSlowMax\x{} slower on \GpuCpuFactorSlowMaxGraph, whose large fronts the GPU factorizes at a high rate.

\subsection{Several GPUs}
\label{sec:multigpu}

\begin{table}[t]
\caption{Our solver and Fast-APSP on several B200s (seconds).}
\label{tab:multigpu}
\centering\footnotesize\setlength{\tabcolsep}{3pt}
\begin{tabular}{@{}lrrrrrrr@{}}
\toprule
 & & \multicolumn{2}{c}{fewest GPUs} & \multicolumn{2}{c}{8 GPUs} & \multicolumn{2}{c@{}}{speedup (\x)} \\
\cmidrule(lr){3-4}\cmidrule(lr){5-6}\cmidrule(l){7-8}
Graph & $n$ & GPUs & ours & ours & Fast-APSP & star & ours \\
\midrule
598a & 110{,}971 & 1 & 0.750 & 0.368 & 15.5 & 5.5 & 42 \\
luxembourg\_osm & 114{,}599 & 1 & 0.108 & 0.085 & 12.6 & 4.6 & 149 \\
web-sk-2005 & 121{,}422 & 1 & 0.141 & 0.108 & 6.33 & 3.9 & 58 \\
usroads-48 & 126{,}146 & 1 & 0.141 & 0.125 & 15.6 & 4.9 & 125 \\
fe\_ocean & 143{,}437 & 1 & 0.627 & 0.272 & 46.3 & 6.2 & 170 \\
\midrule
geo.\ mean & & & & & & 5.0 & 95 \\
\midrule
USA-t-NY & 264{,}346 & 2 & 0.298 & 0.277 & 74.5 & 3.4 & 269 \\
USA-t-BAY & 321{,}270 & 3 & 0.408 & 0.391 & 84.1 & 2.4 & 215 \\
USA-t-COL & 435{,}666 & 5 & 0.571 & 0.389 & 245 & 1.8 & 630 \\
\bottomrule
\end{tabular}

\par\smallskip{\footnotesize Fewest: the fewest GPUs that hold the output. Speedup: of the star alone, from the fewest GPUs to \GpuMultiMax; of the whole call over Fast-APSP, on \GpuMultiMax. Last three rows: DIMACS road networks.\par}
\end{table}

Several GPUs hold outputs that one GPU cannot: the distance matrices of USA-t-NY, USA-t-BAY, and USA-t-COL (280, 413, and 759\,GB) take \GpuRoadEightUSATNY, \GpuRoadEightUSATBAY, and \GpuRoadEightUSATCOL\,s on \GpuMultiMax{} B200s, \GpuFapEightRoadsRange\x{} faster than Fast-APSP, and the largest star we computed, delaunay\_n19 ($n = \GpuMaxNMulti$, a \GpuMaxNMultiTB\,TB distance matrix), takes \GpuMaxNMultiTime\,s on \GpuMaxNMultiTimeGpus{} B200s. On Fast-APSP's graphs, our solver is \GpuFapOneGeo\x{} faster than Fast-APSP on one B200 (geometric mean, \GpuFapOneRange\x) and \GpuFapEightGeo\x{} faster on \GpuMultiMax{} (\GpuFapEightRange\x; 60\x{} vs.\ its kernels; Table~\ref{tab:multigpu}); on one GPU it is \GpuFapOneVsEightGeo\x{} faster than Fast-APSP on \GpuMultiMax. The star alone speeds up \GpuFapCloSpeedEightGeo\x{} from 1 to \GpuMultiMax{} GPUs (geometric mean; efficiency \GpuEffEightClosure\%), with no data moving between GPUs. The whole call scales less (efficiency \GpuEffEight\%): its setup (the symbolic analysis, the factorization, and the copies of the factors) does not shrink and takes \GpuFloorShareEight\% of the call on \GpuMultiMax{} GPUs; with new weights, the symbolic analysis is reused and the efficiency is \GpuEffEightReuse\%. Fast-APSP scales better (\GpuFapEffEight\%), from times two orders of magnitude longer.

\subsection{CPU scaling and reuse of the factorization}
\label{sec:cpu}

\begin{figure}[t]
\centering
\begingroup
\def\stripH{8.4}%
\def\scW{99}\def\scSep{12}%
\pgfmathsetmacro\scXlab{(2*\scW+\scSep)/(2*\scW)}%
\def\strip#1{\fill[black!12] (rel axis cs:0,1) rectangle ([yshift=\stripH pt]rel axis cs:1,1);
  \node[font=\scriptsize, text=black!85, anchor=base west, inner sep=0pt] at ([xshift=2pt, yshift=\stripH pt/2-2.39pt]rel axis cs:0,1) {#1};}%
\def\numa{\pgfonlayer{axis background}\fill[pattern=north east lines, pattern color=black!16] (axis cs:22.627,\scYmin) rectangle (rel axis cs:1,1);\endpgfonlayer}%
\def\scYmin{1}\def\scYmax{1500}%
\pgfplotsforeachungrouped \scI in {0,...,3}{%
  \pgfplotstableread{data/scaling_\scI.dat}\scTab
  \pgfplotstablegetrowsof{\scTab}\pgfmathtruncatemacro\scLast{\pgfplotsretval-1}%
  \pgfplotsforeachungrouped \scR in {0,...,\scLast}{\pgfplotsforeachungrouped \scC in {ours,gap,dij}{%
    \pgfplotstablegetelem{\scR}{\scC}\of\scTab
    \ifdefstring{\pgfplotsretval}{nan}{}{%
      \pgfmathsetmacro\scYmin{min(\scYmin,\pgfplotsretval/1.3)}\pgfmathsetmacro\scYmax{max(\scYmax,1.4*\pgfplotsretval)}}}}}%
\begin{tikzpicture}[trim left=-34pt, trim right=\columnwidth-34pt]
\begin{groupplot}[group style={group size=2 by 2, horizontal sep=\scSep pt, vertical sep=14.5pt,
      xticklabels at=edge bottom, yticklabels at=edge left},
    love axis, set layers, scale only axis, width=\scW pt, height=48pt,
    xmode=log, ymode=log, log basis x=2, log basis y=10, xmin=0.8, xmax=80, ymin=\scYmin, ymax=\scYmax,
    xtick={1,2,4,8,16,32,64}, xticklabels={1,2,4,8,16,32,64}, ytick={0.1,1,10,100,1000,10000},
    yticklabel={\pgfmathtruncatemacro\e{round(\tick)}$10^{\e}$}, yticklabel style={font=\footnotesize},%
    xminorticks=false, yminorticks=false, clip=false]
  \nextgroupplot[xtick style={draw=none}, inside legend, legend columns=3, reverse legend,
      legend style={name=scLegend, draw=none, at={([xshift=\scSep pt/2, yshift=\stripH pt+2.4pt]rel axis cs:1,1)}, anchor=south,
      /tikz/every even column/.append style={column sep=6pt}}]
    \strip{finan512}\numa
    \addplot[dijkstra] table[x=nt, y=dij] {data/scaling_0.dat};\addlegendentry{$n$ runs of Dijkstra}
    \addplot[deltastep] table[x=nt, y=gap] {data/scaling_0.dat};\addlegendentry{$n$ runs of $\Delta$-stepping}
    \addplot[ours] table[x=nt, y=ours] {data/scaling_0.dat};\addlegendentry{ours}
  \nextgroupplot[xtick style={draw=none}, ytick style={draw=none}]
    \strip{net4-1}\numa
    \addplot[dijkstra] table[x=nt, y=dij] {data/scaling_1.dat};
    \addplot[deltastep] table[x=nt, y=gap] {data/scaling_1.dat};
    \addplot[ours] table[x=nt, y=ours] {data/scaling_1.dat};
  \nextgroupplot[xlabel={threads}, xlabel style={at={(ticklabel cs:\scXlab)}, inner sep=0pt, yshift=-3.33pt}]
    \strip{email-Enron}\numa
    \addplot[dijkstra] table[x=nt, y=dij] {data/scaling_2.dat};
    \addplot[deltastep] table[x=nt, y=gap] {data/scaling_2.dat};
    \addplot[ours] table[x=nt, y=ours] {data/scaling_2.dat};
  \nextgroupplot[ytick style={draw=none}]
    \strip{wing}\numa
    \addplot[dijkstra] table[x=nt, y=dij] {data/scaling_3.dat};
    \addplot[deltastep] table[x=nt, y=gap] {data/scaling_3.dat};
    \addplot[ours] table[x=nt, y=ours] {data/scaling_3.dat};
\end{groupplot}
\draw[black!25, line width=0.3pt] (group c1r1.west |- scLegend.south) rectangle (group c2r1.east |- scLegend.north);
\path ([yshift=\stripH pt]group c1r1.north west) -- (group c1r2.south west) coordinate[midway] (ymid);
\node[rotate=90, anchor=south, font=\footnotesize] at ([xshift=-23pt]ymid) {time (s)};
\end{tikzpicture}%
\endgroup\par%
\caption{Strong scaling on CPUs, on SuperFW's scaling graphs: time to all distances, ours and $n$ single-source runs. Hatched: two and four NUMA regions, with memory interleaved.}
\label{fig:scaling}
\end{figure}
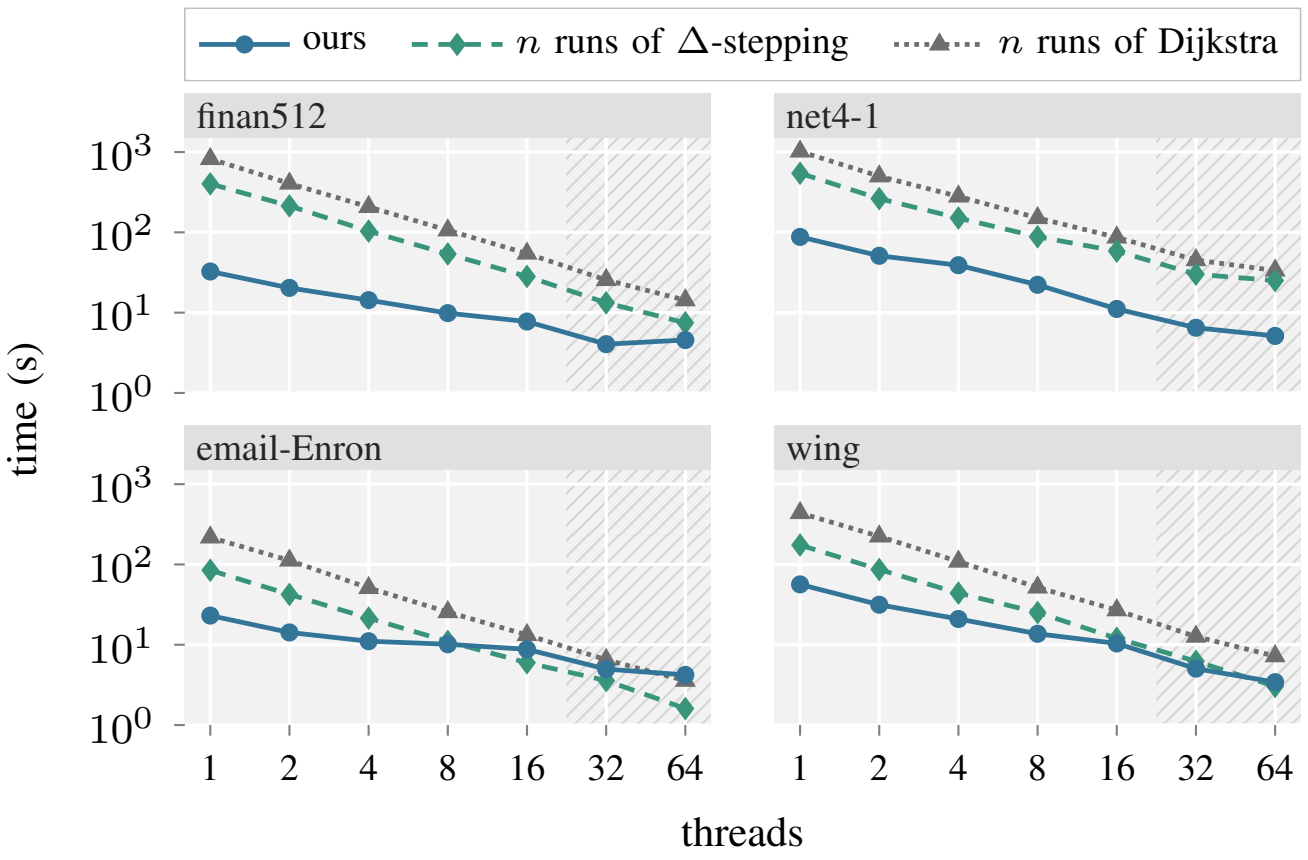

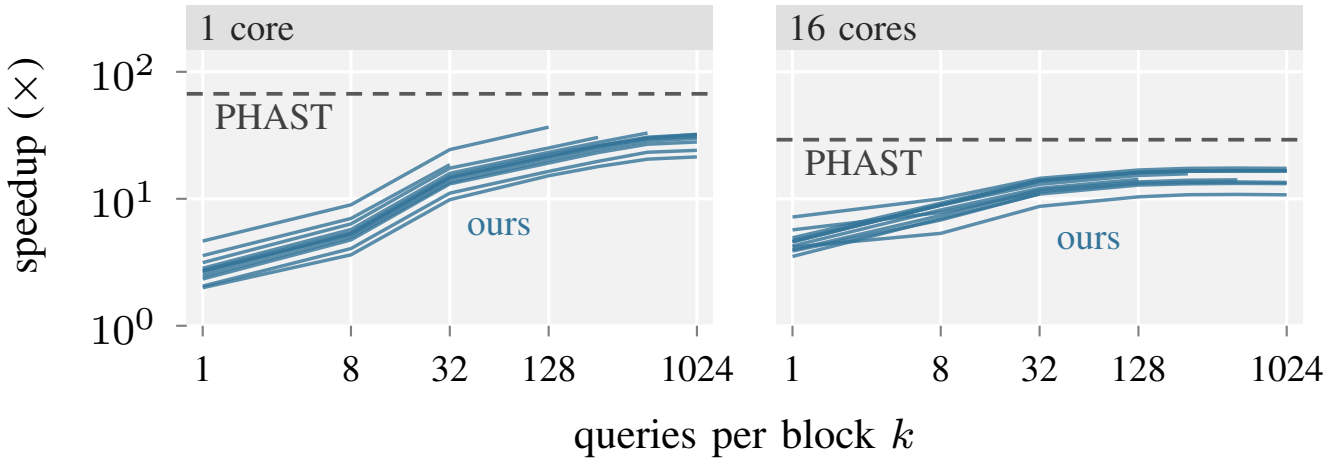
\begin{figure}[t]
\centering
\begingroup
\def\stripH{8.4}%
\def\ruW{99}\def\ruSep{12}%
\pgfmathsetmacro\ruXlab{(2*\ruW+\ruSep)/(2*\ruW)}%
\def\strip#1{\fill[black!12] (rel axis cs:0,1) rectangle ([yshift=\stripH pt]rel axis cs:1,1);
  \node[font=\scriptsize, text=black!85, anchor=base west, inner sep=0pt] at ([xshift=2pt, yshift=\stripH pt/2-2.39pt]rel axis cs:0,1) {#1};}%
\pgfplotstableread{data/reuse.dat}\ruTab
\pgfplotstablegetrowsof{\ruTab}\pgfmathtruncatemacro\ruLast{\pgfplotsretval-1}%
\def\ruYmin{1}\pgfmathsetmacro\ruYmax{max(150,1.4*\PhastRefOne,1.4*\PhastRefSixteen)}%
\pgfplotsforeachungrouped \ruR in {0,...,\ruLast}{%
  \pgfplotstablegetelem{\ruR}{k}\of\ruTab \ifnum\pgfplotsretval=32 \edef\ruRa{\ruR}\fi \ifnum\pgfplotsretval=128 \edef\ruRb{\ruR}\fi}%
\def\ruLowOne{1000}\def\ruLowSixteen{1000}%
\def\ruScan#1#2{%
  \pgfplotsforeachungrouped \ruI in {0,...,\ReuseLast}{%
    \pgfplotsforeachungrouped \ruR in {0,...,\ruLast}{%
      \pgfplotstablegetelem{\ruR}{s#1_\ruI}\of\ruTab
      \ifdefstring{\pgfplotsretval}{nan}{}{%
        \pgfmathsetmacro\ruYmin{min(\ruYmin,\pgfplotsretval/1.3)}\pgfmathsetmacro\ruYmax{max(\ruYmax,1.4*\pgfplotsretval)}}}%
    \pgfplotstablegetelem{\ruRa}{s#1_\ruI}\of\ruTab \let\ruA\pgfplotsretval
    \pgfplotstablegetelem{\ruRb}{s#1_\ruI}\of\ruTab \let\ruB\pgfplotsretval
    \ifdefstring{\ruA}{nan}{}{\ifdefstring{\ruB}{nan}{}{\pgfmathsetmacro#2{min(#2,sqrt(\ruA*\ruB))}}}}}%
\ruScan{1}{\ruLowOne}\ruScan{16}{\ruLowSixteen}%
\begin{tikzpicture}[trim left=-34pt, trim right=\columnwidth-34pt,
    line name/.style={font=\scriptsize, inner sep=1pt, fill=black!5},%
    phast name/.style={pos=0.04, anchor=north west, line name, text=black!75, yshift=-0.5pt},
    ours name/.style={line name, text=oursc, anchor=north, yshift=-4.5pt}]
\begin{groupplot}[group style={group size=2 by 1, horizontal sep=\ruSep pt, yticklabels at=edge left},
    love axis, scale only axis, width=\ruW pt, height=52pt,
    xmode=log, log basis x=2, ymode=log, log basis y=10, xmin=0.8, xmax=1280, ymin=\ruYmin, ymax=\ruYmax,
    xtick={1,8,32,128,1024}, xticklabels={1,8,32,128,1024}, ytick={0.1,1,10,100,1000},
    yticklabel={\pgfmathtruncatemacro\e{round(\tick)}$10^{\e}$}, yticklabel style={font=\footnotesize},%
    xminorticks=false, yminorticks=false, clip=false,
    network/.style={oursc, line width=0.65pt, opacity=0.8, forget plot},%
    phast/.style={black!65, densely dashed, line width=0.7pt, domain=0.8:1280, samples=2}]
  \nextgroupplot[xlabel={queries per block $k$}, xlabel style={at={(ticklabel cs:\ruXlab)}, inner sep=0pt, yshift=-3.33pt}]
    \strip{1 core}
    \pgfplotsinvokeforeach{0,...,\ReuseLast}{\addplot[network] table[x=k, y=s1_#1] {\ruTab};}
    \addplot[phast] {\PhastRefOne} node[phast name] {PHAST};
    \node[ours name] at (axis cs:64,\ruLowOne) {ours};
  \nextgroupplot[ytick style={draw=none}]%
    \strip{16 cores}
    \pgfplotsinvokeforeach{0,...,\ReuseLast}{\addplot[network] table[x=k, y=s16_#1] {\ruTab};}
    \addplot[phast] {\PhastRefSixteen} node[phast name] {PHAST};
    \node[ours name] at (axis cs:64,\ruLowSixteen) {ours};
\end{groupplot}
\path ([yshift=\stripH pt]group c1r1.north west) -- (group c1r1.south west) coordinate[midway] (ymid);
\node[rotate=90, anchor=south, font=\footnotesize] at ([xshift=-23pt]ymid) {speedup ($\times$)};
\end{tikzpicture}%
\endgroup\par%
\caption{Queries on the DIMACS road networks: speedup per query over one $\Delta$-stepping run on the same cores, against the block size~$k$ (ours: the best layout and division of threads per~$k$). Dashed: PHAST's best per tree (median).}
\label{fig:reuse}
\end{figure}

On CPUs, the star is bound by memory bandwidth (Figure~\ref{fig:scaling}): within one NUMA region, whose bandwidth grows only from \StreamOne{} to \StreamSixteen\,GB/s between 1 and 16 threads (STREAM triad), it speeds up \ScaleOneRegion\x, and from 16 to 32 threads, with a second region's memory channels, \ScaleSecondRegion\x, while the $n$ independent single-source runs scale almost perfectly (\GapScaleSixtyFour\x{} on 64 cores for $\Delta$-stepping). On 64 cores, our star remains faster than $n$ runs of $\Delta$-stepping on net4-1 (\LeadSixtyFourNet\x) and finan512 (\LeadSixtyFourFinan\x) and falls behind on wing (\LeadSixtyFourWing\x) and email-Enron (\LeadSixtyFourEmailEnron\x); a GPU's memory bandwidth, two orders of magnitude higher, removes this limit.

The factorization answers single-source and single-target queries (Figure~\ref{fig:reuse}). On the \QueryNets{} DIMACS road networks, one query is \QueryOneDeltaRange\x{} faster than $\Delta$-stepping on one core and \QuerySixteenDeltaRange\x{} faster on 16 cores, and blocks of queries are \QueryBlockDeltaRange\x{} faster per query on one core. PHAST, specialized for road networks, is faster still (\PhastSingleRange\x{} per query on one core, \PhastBlockRange\x{} in blocks), but its preprocessing takes \PrepCHRange\x{} longer than ours, and that of customizable contraction hierarchies \PrepCCHRange\x{} longer.

\subsection{Other semirings}
\label{sec:semirings}

The same code computes all-pairs maximum-capacity paths, here with a random capacity per arc, so the problem is directed and the maximum-spanning-tree method~\cite{hu1961} does not apply. The star is faster than $n$ runs of widest-path Dijkstra on \BottleneckWins{} of the \BottleneckGraphs{} graphs (median \BottleneckMedian\x, up to \BottleneckMax\x; Boost's generic Dijkstra~\cite{siek2002boost}, whose results match ours exactly, gives similar ratios, up to \BottleneckBoostMax\x), and on the graphs with more than 50{,}000 vertices it stays within \BottleneckVsTropical\% of the tropical star's time.
On one B200, over ROME's 16 graphs plus 598a and luxembourg\_osm, the star in \texttt{Float32} takes \GpuSrTimesRange\x{} the time of the tropical star over the max-plus, min-times, and max-times semirings (geometric mean), \GpuSrBottleneckRange\x{} over the two bottleneck semirings, and \GpuSrPlusProdGeo\x{} over the probability semiring. On \GpuSrCheckCols{} sampled columns per graph, every result matches the CPU's star in the same semiring, exactly for the bottleneck semirings and to within $\GpuSrMaxRelErr$ relative error otherwise. In \texttt{Float64} the star is \GpuSrDblRange\x{} slower than the tropical one in \texttt{Float32}.

\subsection{Limitations}
\label{sec:limits}

The star is slow where the factors are dense: on the graphs with the highest fill, the scale-free and expander-like EB\_16384\_64 and hypercube\_14, label-setting algorithms are faster on CPUs, and on the nearly dense graphs, dense Floyd--Warshall on the GPU is faster; the fill ratio, known after the symbolic analysis, predicts both. Where a graph has many arcs but little fill, as net4-1, the symbolic analysis on the CPU dominates, and on several GPUs the CPU's phases limit the scaling. The $n^2$ output bounds one CPU NUMA region to $n \approx 110{,}000$ in \texttt{Float64}, and one B200 as in Section~\ref{sec:gpu}; larger outputs must be distributed or streamed. We compute distances only; paths need a successor matrix, recoverable from the distances and $A$.

\section{Related Work}
\label{sec:related}

This work builds on the algebra of path problems, high-performance shortest-path algorithms, route planning, and sparse direct solvers.

\emph{Algebraic path problems.} The equivalence between path problems and linear algebra goes back to Carr\'e~\cite{carre1971}, who solved them in closed semirings by Gaussian elimination; Backhouse and Carr\'e gave the triangular factorization and its solves~\cite{backhouse1975}, and Lehmann~\cite{lehmann1977}, Tarjan~\cite{tarjan1981unified}, and Rote~\cite{rote1990} developed the algebra. Pan and Reif parallelized nested dissection for path algebra problems~\cite{pan1989path}. We bring this direct approach to parallel CPUs and GPUs.

\emph{All-pairs shortest paths.} APSP is computed either by $n$ single-source searches, such as Dijkstra's algorithm or $\Delta$-stepping~\cite{meyer2003delta}, or directly, by Floyd--Warshall, whose blocked versions improve locality on CPUs and GPUs~\cite{venkataraman2003,buluc2010} and scale in distributed memory~\cite{solomonik2013,sao2021}. SuperFW~\cite{sao2020superfw} adds nested dissection and supernodes on CPUs, ROME ports it to GPUs by restructuring its irregular, conflicting updates~\cite{luo2026rome}, and Fast-APSP combines Floyd--Warshall within parts with Dijkstra's algorithm between them on up to 2048 GPUs~\cite{yang2023fastapsp}. All compute the distance matrix directly; we factorize once and compute each row of the star independently, without update conflicts or communication between GPUs, for directed graphs and other semirings. Separator decompositions give parallel and planar shortest-path algorithms~\cite{cohen1996separator,frederickson1991planar}. Closest to our star, Planken et al.\ compute all-pairs shortest paths sequentially by elimination along a vertex ordering, in $O(n^2\omega)$ time, and in $O(nm)$ time on chordal graphs~\cite{planken2012}.

\emph{Route planning.} Contraction hierarchies~\cite{geisberger2008ch} are elimination in the tropical semiring, split into a symbolic and a numeric phase when customizable~\cite{dibbelt2016cch}, and PHAST~\cite{delling2013phast} computes one-to-all distances by a triangular solve, a sweep in reverse contraction order, for several sources at once; restricted and batched variants and the links to elimination trees and tree decompositions build on these ideas~\cite{delling2011rphast,buchhold2019cch,bauer2016searchspace,chaudhuri2000treewidth}. We extend them to other semirings, negative weights, dense right-hand sides, and the whole star.

\emph{Semiring linear algebra.} The GraphBLAS~\cite{kepner2016graphblas,davis2019graphblas} standardizes semiring products, on which LAGraph builds iterative graph algorithms~\cite{mattson2019lagraph}; we provide the direct counterpart.

\emph{Sparse direct solvers.} Our solver is a multifrontal LU factorization~\cite{duff1983multifrontal,liu1992multifrontal,amestoy2001mumps} over a semiring, built on elimination trees~\cite{liu1990etree}, block triangular forms~\cite{duff1978btf,davis2010klu}, treewidth preprocessing~\cite{bodlaender2005}, and GPU factorization of the largest fronts~\cite{rennich2016gpu}. Solves with sparse right-hand sides visit only the reach of their nonzeros~\cite{gilbert1988peierls,gilbert1994predicting,amestoy2019sparserhs}, and the selected entries of the inverse that point-to-point queries need have been computed in multifrontal solvers~\cite{amestoy2012inverse,amestoy2015inverse} and by selected inversion~\cite{lin2011selinv}.

\section{Conclusion}

We have presented an algorithm for the algebraic path problem based on sparse LU factorization. It works in two parts: first factorizing the input matrix, and then performing a pair of triangular solves against the identity. Most of the work is done by the solves, whose rows are independent and can be computed in parallel without write conflicts. On an NVIDIA B200 GPU, our implementation computes all-pairs shortest paths \GpuRomeGeo\x{} faster than ROME on ROME's test set, and on \GpuMultiMax{} GPUs it is \GpuFapEightGeo\x{} faster than Fast-APSP (geometric means). Furthermore, the factorization can be reused to answer single-source queries, which are \QueryOneDeltaRange\x{} faster than $\Delta$-stepping on one core, and the same code solves path problems over other semirings. The algorithm is limited by fill: on graphs whose factors are dense, label-setting algorithms and dense Floyd--Warshall are faster. Future work includes point-to-point queries, a parallel symbolic factorization, and distributed memory.

\noindent\textit{Acknowledgment:} Research supported by the AFOSR University Center of Excellence on Compositional Dynamics, Optimization, and Control. We thank UF Research Computing for HiPerGator. The authors used Claude (Anthropic) to edit the text. The authors checked all of it and take full responsibility for the content.

\def\IEEEbibitemsep{0pt}
\bibliographystyle{IEEEtran}
\bibliography{refs}

\end{document}